\pdfoutput=1
\documentclass[11pt]{article}

\usepackage[T1]{fontenc}
\usepackage[utf8]{inputenc}
\usepackage[a4paper,margin=24mm]{geometry}
\usepackage{amsmath,mathtools}
\usepackage{amsthm}
\usepackage{newtxtext}
\usepackage[varvw]{newtxmath}
\usepackage{microtype}
\usepackage{booktabs}
\usepackage{multirow}
\usepackage{array}
\usepackage{graphicx}
\usepackage{xcolor}
\usepackage{caption}
\usepackage{enumitem}
\usepackage{tikz}
\usetikzlibrary{arrows.meta,positioning,shapes.geometric,fit,backgrounds,calc}
\usepackage[numbers,sort&compress]{natbib}
\usepackage[colorlinks=true,linkcolor=blue!50!black,citecolor=blue!50!black,urlcolor=blue!50!black]{hyperref}
\usepackage{authblk}

\graphicspath{{./figures/}}
\definecolor{NavyTitle}{HTML}{0F2942}
\definecolor{TealMain}{HTML}{0D7377}
\definecolor{CrimsonAcc}{HTML}{9F1239}
\definecolor{SlateBox}{HTML}{334155}
\definecolor{SoftBg}{HTML}{F8FAFC}
\definecolor{AmberBg}{HTML}{FFFBEB}

\theoremstyle{definition}
\newtheorem{definition}{Definition}[section]
\theoremstyle{plain}
\newtheorem{proposition}{Proposition}[section]
\theoremstyle{remark}
\newtheorem{remark}{Remark}[section]

\title{\textbf{Building on HINA: Exploring Complementary\\
Static and Temporal Higher-Order Topological Extensions\\
in Human--AI Co-Writing}}

\author[1]{Koichi Yasutake\thanks{Corresponding author. Email: \texttt{ystake@hiroshima-u.ac.jp}}}
\author[2]{Hitoshi Inoue\thanks{Email: \texttt{jinoue@nakamura-u.ac.jp}}}

\affil[1]{Graduate School of Humanities and Social Sciences, Hiroshima University, Japan}
\affil[2]{Faculty of Business, Marketing and Distribution, Nakamura Gakuen University, Japan}

\date{December 2026}

\begin{document}
\maketitle

\begin{abstract}
Heterogeneous Interaction Network Analysis (HINA) provides a parsimonious three-level framework for modeling multi-entity learning interactions. Building on HINA, we evaluate two higher-order extensions on the CoAuthor human--AI co-writing corpus ($N = 1{,}434$ sessions, $60$ writers, $14$ behavioral codes): (i)~static \textbf{T-HINA} using bipartite Dowker complexes against Curveball nulls, and (ii)~temporal \textbf{TT-HINA} capturing directed sink--source asymmetry, directed flag transitivity, regular GLMY path homology, and non-Markovian 3-burst mediation against within-session sequence permutations. Across writer-grouped cross-validation, linear mixed models, and minimum description length (MDL) cluster analysis, static T-HINA saturates in this 14-code vocabulary ($D_2 = 115/120$, $p = 0.879$) without predictive gain, consistent with HINA's effective static characterization. Conversely, TT-HINA complements rather than replaces HINA: HINA alone outperforms TT-HINA alone on authorship ownership ($\mathrm{AUC}\ 0.8437$ vs.\ $0.7418$), whereas combining both improves ownership ($+0.0375$, $p = 0.002$) and genre ($+0.0380$, $p = 0.011$) classification, characterizes temporal substructure inside HINA's largest MDL community ($n = 842$, $p = 7.15 \times 10^{-10}$), and explains additional variance in AI suggestion acceptance ($\chi^2(7) = 88.14$, $p = 2.98 \times 10^{-16}$) beyond all 14 static behavioral proportions. Results hold across backbone thresholds, $B = 10{,}000$ permutations, and Winsorization, motivating an optional fourth analytical layer with interpretive guardrails.


\smallskip
\noindent\textbf{Code Availability:} \url{https://github.com/igu-lab/chronoplex} (study replication suite in \texttt{papers/2026\_tt\_hina/}; archived release v0.2.0 at \href{https://doi.org/10.5281/zenodo.24636993}{\texttt{doi:10.5281/zenodo.24636993}}).
\end{abstract}

\section{Introduction}
\label{sec:intro}

Learning in contemporary digital ecosystems rarely unfolds through homogeneous peer-to-peer ties alone. Instead, learners dynamically coordinate cognitive, metacognitive, and interface actions across heterogeneous actants---including pedagogical tasks, writing environments, and generative artificial intelligence (AI) systems~\citep{cheng2024evidence,feng2026hina}. To model such multi-entity traces without collapsing semantic distinctions, Feng, He, Ga\v{s}evi\'{c}, and Kirkley introduced \emph{Heterogeneous Interaction Network Analysis} (HINA)~\citep{feng2025hina,feng2026hina}. Grounded in network science principles, HINA represents learners, learning objects, tools, and coded behaviors as distinct node sets within bipartite or tripartite heterogeneous interaction networks (HINs), providing a unified, statistically principled and interpretable three-level framework: (1)~individual-level summative measures of interaction \emph{quantity} (intensity) and \emph{diversity} (Shannon entropy across target entities), (2)~dyadic-level statistical edge \emph{pruning} against degree-aware null distributions to isolate associations above chance expectations, and (3)~meso-level nonparametric \emph{clustering} via minimum description length (MDL) to identify learner profiles without arbitrary cluster-count tuning~\citep{feng2025hina,feng2026hina}.

Because HINA operates on a shared, parsimonious bipartite or tripartite incidence structure, it naturally motivates a methodological question at the intersection of learning analytics and higher-order network science~\citep{lambiotte2019higher,battiston2020networks,kirkley2025reducibility}. In network science, moving ``beyond pairwise interactions'' encompasses two mathematically distinct directions~\citep{lambiotte2019higher,yasutake2026beyond}:
\begin{enumerate}[leftmargin=1.8em,itemsep=2pt]
  \item \textbf{Static multi-way co-occurrence (simplicial/hypergraph lifting)}: representing simultaneous $k$-body co-occurrences among entities within episodes or cohorts via hypergraphs or Dowker simplicial complexes~\citep{dowker1952homology,chowdhury2018dowker,yasutake2026beyond}, and testing whether multi-way structure adds information beyond lower-order projections~\citep{kirkley2025reducibility}.
  \item \textbf{Temporal and directed pathway topology}: preserving edge orientation, sequential transition order, convergence--divergence asymmetry, directed cycle closure, and non-Markovian multi-step memory along ordered event trajectories~\citep{grigoryan2012path,chowdhury2018pph,lutgehetmann2020flagser,lambiotte2019higher,yasutake2026directed}.
\end{enumerate}

Importantly, adding higher-order mathematical structure does not automatically yield analytical value in educational research~\citep{kirkley2025reducibility}. Depending on vocabulary size, interaction density, and coding granularity, a higher-order construction may either characterize complementary interaction regularities or largely re-encode variance already captured by HINA's parsimonious three-level summaries. Rather than assuming all higher-order constructions are beneficial---or proposing a substitute for HINA---this study treats higher-order extension as an \emph{empirical design question} aimed at informing the continued development of HINA-based workflows.

Specifically, we examine human--AI collaborative writing in the CoAuthor corpus~\citep{lee2022coauthor} annotated with the LAK'24 evidence-centered assessment coding scheme~\citep{cheng2024evidence} ($N = 1{,}434$ writing sessions by $60$ authors; $14$ behavioral codes spanning human composition, revision, cursor navigation, and AI suggestion querying, inspection, acceptance, dismissal, and revision). Using the developers' \texttt{hina} Python package~\citep{feng2025hina} as our methodological foundation, we formulate and compare two candidate higher-order extensions:
\begin{itemize}[leftmargin=1.6em,itemsep=2pt]
  \item \textbf{T-HINA (Static Topological Extension)}: constructs Dowker simplicial complexes~\citep{chowdhury2018dowker,yasutake2026beyond} both at the cohort level (directly on HINA's statistically pruned bipartite backbone) and at the session level (on sentence-episode $\times$ behavior incidence matrices), standardizing multi-way simplicial counts against exact degree-preserving Curveball null models~\citep{strona2014curveball}.
  \item \textbf{TT-HINA (Temporal--Topological Extension)}: operates on each session's run-length compressed behavioral burst sequence and recurrent directed transition digraph ($\tau \ge 2$), computing Dowker Sink--Source 2-simplex asymmetry ($I_{\mathrm{asym}}$), directed flag 2-simplices ($\mathrm{dFlag}_2$), first regular GLMY path Betti number ($\beta_1^{\mathrm{path}}$) and diamond closure ratio ($r_{\mathrm{diam}}$), and non-Markovian 3-burst sequence metrics ($r_{\mathrm{real}}, r_{A\to B\to A}, r_{\mathrm{H\to AI\to H}}$), all $Z$-standardized against within-session temporal-order shuffle nulls that hold static behavioral frequencies fixed.
\end{itemize}

\subsection{Research Questions and Contributions}
We address three research questions:
\begin{itemize}[leftmargin=1.6em,itemsep=2pt]
  \item \textbf{RQ1 (Static and Temporal Incremental Validity)}: How do static T-HINA and temporal TT-HINA compare in providing incremental predictive and explanatory validity relative to HINA across binary session conditions (authorship ownership and writing genre) and continuous session outcomes (human-written text share and AI suggestion acceptance rate)?
  \item \textbf{RQ2 (Marginal Frequency Control and Within-Cluster Substructure)}: Does temporal topology explain additional variance under a static control incorporating \emph{all 14 individual behavioral proportions}, and can it refine mesoscale resolution by characterizing temporal substructure within HINA's MDL communities?
  \item \textbf{RQ3 (Parametric Sensitivity and Null-Model Convergence)}: To what extent do these empirical findings remain stable across variations in the directed backbone threshold ($\tau \in \{1, 2, 3\}$), tenfold scaling of permutation replicates ($B = 1{,}000$ vs.\ $10{,}000$), extreme-tail Winsorization ($|Z| \le 10$ and $|Z| \le 5$), and minimum session-length cutoffs?
\end{itemize}

Our contributions are fourfold:
\begin{enumerate}[leftmargin=1.8em,itemsep=2pt]
  \item \textbf{Selective Higher-Order Extension Principle}: Connecting prior analyses of co-occurrence complexes~\citep{yasutake2026beyond} and directed transition topology~\citep{yasutake2026directed} to HINA~\citep{feng2025hina,feng2026hina}, we clarify why static multi-way simplices (T-HINA) saturate in compact behavioral vocabularies such as this 14-code scheme---consistent with HINA's effective static characterization---whereas temporal directed topology (TT-HINA) captures complementary sequential regularities.
  \item \textbf{Leakage-Free and Marginal-Controlled Empirical Evaluation}: Using writer-grouped cross-validation (\texttt{StratifiedGroupKFold} by \texttt{worker\_id} with cluster-bootstrapped $\Delta\mathrm{AUC}$) and exact maximum-likelihood random-intercept linear mixed models (LMMs), we show how HINA and TT-HINA complement one another: HINA alone outperforms TT-HINA alone on ownership ($0.8437$ vs.\ $0.7418$), integrating both improves ownership ($0.8812$, $p = 0.002$) and genre ($0.6282$, $p = 0.011$), and TT-HINA explains additional variance in AI suggestion acceptance ($\chi^2(7) = 88.14$, $p = 2.98 \times 10^{-16}$) beyond all 14 static action proportions.
  \item \textbf{Refining Mesoscale Resolution via Matched Protocol Probing}: Across HINA's $K = 6$ inferred MDL communities, we illustrate how layering TT-HINA onto HINA's largest community (Cluster~3, $n = 842$, $58.7\%$ of sessions) characterizes internal temporal variation and guides matched-pair qualitative protocol probing of human--AI co-writing workflows.
  \item \textbf{Sensitivity Diagnostics and Conceptual Extension Roadmap}: Through $B = 10{,}000$ permutation checks and $\tau \in \{1, 2, 3\}$ evaluations, we analyze discrete rare-event variance scaling in path-homological $Z$-scores, verify inferential stability under Winsorization, and outline an optional fourth analytical layer that preserves HINA's three-level architecture alongside explicit interpretive guardrails.
\end{enumerate}

\section{Background and Related Work}
\label{sec:related}

\subsection{Heterogeneous Interaction Network Analysis in Learning Analytics}
Network-analytic methodologies in learning analytics have expanded from human--human social network analysis toward process-oriented frameworks including Epistemic Network Analysis (ENA)~\citep{elmoazen2022ena}, Transition Network Analysis (TNA)~\citep{saqr2025tna,saqr2026nestimate}, and Heterogeneous Interaction Network Analysis (HINA)~\citep{feng2025hina,feng2026hina}. Whereas ENA models weighted co-occurrences among coded discourse elements and TNA models Markovian transition probabilities among sequential learning states, HINA addresses a core representational requirement in digitally mediated learning: preserving heterogeneity across distinct entity sets (e.g., students, groups, coded behaviors, digital resources, and AI tools) within a unified bipartite or multipartite graph~\citep{feng2026hina}.

A central strength of HINA lies in its coherent, parsimonious three-level architecture~\citep{feng2025hina,feng2026hina}. From one shared incidence representation, HINA derives node-level participation intensity (\texttt{quantity}) and breadth (\texttt{diversity}), dyadic statistically validated backbones (\texttt{prune\_edges}), and mesoscale learner clusters (\texttt{hina\_communities} via MDL). Relatedly, Kirkley, Felippe, and Battiston~\citep{kirkley2025reducibility} demonstrated from an information-theoretic MDL perspective that higher-order hypergraph representations are not universally preferable to pairwise graphs; rather, structural reducibility depends on whether higher-order simplices capture regularities beyond lower-order marginals. Our study applies this parsimony perspective in learning analytics by empirically evaluating static and temporal higher-order extensions relative to HINA.

\subsection{Matching Topological Constructions to Learning Data Types}
Topological Data Analysis (TDA) provides algebraic invariants---such as simplicial Betti numbers, Dowker duality structures, and path homology---that summarize multi-way connectivity and cyclic organization~\citep{dowker1952homology,chowdhury2018dowker,grigoryan2012path,inoue2026tna}. Recent studies in learning analytics indicate that \emph{the choice of topological construction should align with the structure of the underlying educational data}~\citep{yasutake2026beyond,yasutake2026directed}:
\begin{itemize}[leftmargin=1.6em,itemsep=2pt]
  \item \textbf{Bipartite Co-occurrence Data and Dowker Complexes}: In \emph{Beyond the Clique}~\citep{yasutake2026beyond}, Yasutake, Tsuji, and Inoue compared clique (flag) complexes of projected co-occurrence graphs against Dowker complexes built from observed multi-entity groups. On large Stack Exchange tag networks ($46\%$--$91\%$ phantom clique triangles), clique projections filled hundreds to thousands of 1-dimensional homology classes ($\beta_1$), whereas Dowker complexes distinguished observed simultaneous co-occurrence from pairwise overlap. At the same time, that analysis implies an important data-dependent boundary condition: when the entity vocabulary $d$ is small and episode density is high relative to $\binom{d}{3}$, observed 3-way co-occurrences can themselves fill nearly the entire 1-skeleton, leaving limited scope for additional static simplicial contrast.
  \item \textbf{Directed Transition Data, Flag Complexes, and GLMY Path Homology}: In a companion study on Transition Network Analysis~\citep{yasutake2026directed}, Yasutake and Inoue examined how symmetrizing asymmetric transition matrices affects topological summaries (compared against undirected clique persistent homology in \texttt{Nestimate}~\citep{saqr2026nestimate}). Evaluating Dowker sink/source complexes~\citep{chowdhury2018dowker}, directed flag complexes ($dFl$)~\citep{lutgehetmann2020flagser}, and regular GLMY path homology~\citep{grigoryan2012path,chowdhury2018pph} on collaborative regulation sequences, they showed that directed constructions retain reciprocal 2-cycles ($a \leftrightarrow b$), unfilled directed 3-cycles ($a \to b \to c \to a$), and sink-versus-source convergence asymmetries that undirected symmetrization collapses.
\end{itemize}

The present work connects both lines of inquiry to the heterogeneous human--AI interaction setting modeled by HINA. CoAuthor~\citep{lee2022coauthor,cheng2024evidence} provides $1{,}434$ session-level trajectories nested within $60$ writers interacting with a generative language model across multiple genres and ownership conditions, accompanied by both categorical and continuous process-outcome measures. This empirical setting allows a direct comparison of static Dowker topology (T-HINA) and temporal directed/non-Markovian topology (TT-HINA) as complementary extensions to HINA.

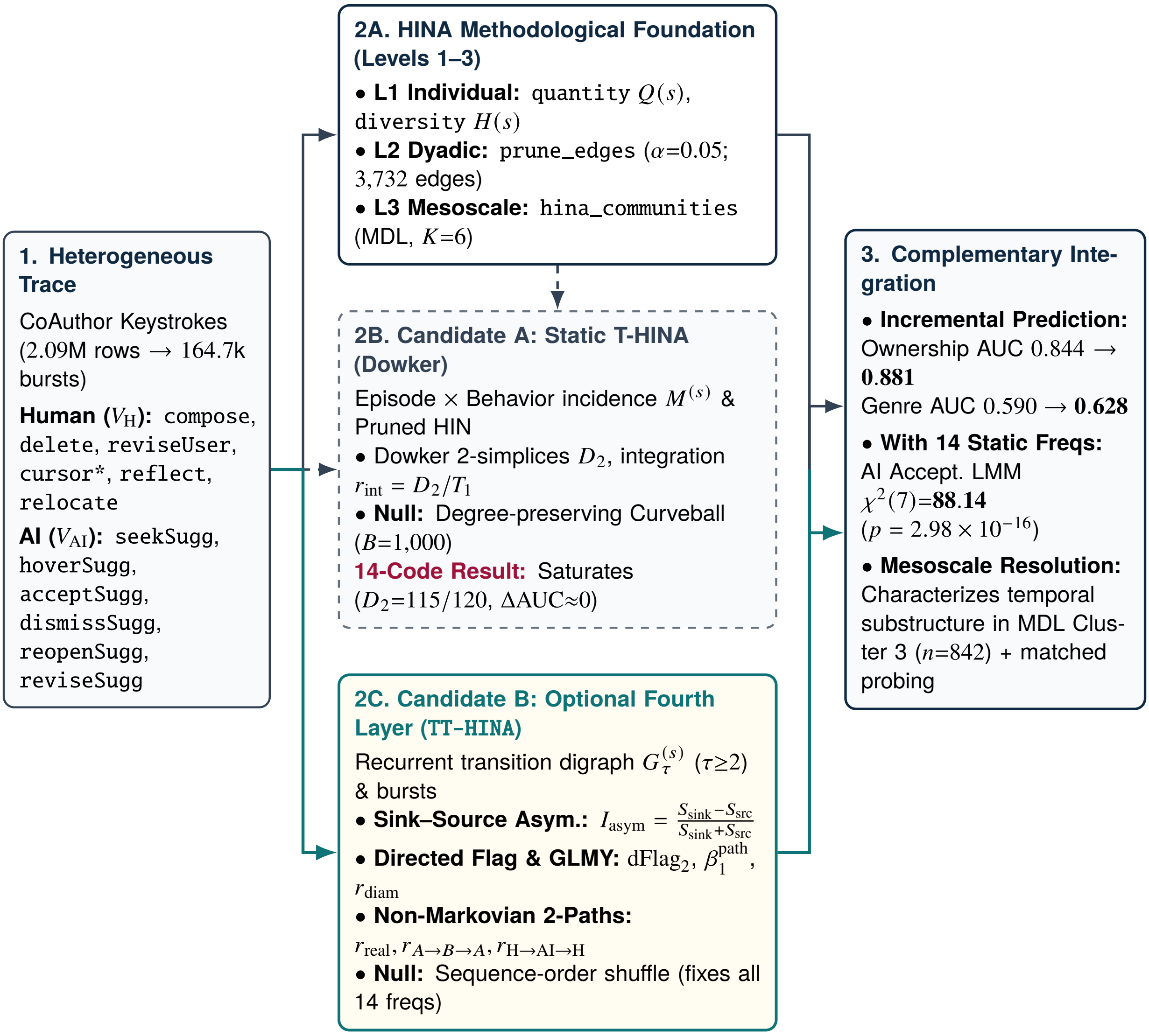
\begin{figure}[t]
\centering
\resizebox{\textwidth}{!}{%
\begin{tikzpicture}[
  font=\sffamily\footnotesize,
  >=Latex,
  box/.style={draw=SlateBox, rounded corners=4pt, line width=0.8pt, align=left, inner sep=6pt},
  arr/.style={->, line width=0.95pt, color=SlateBox}
]

\node[box, fill=SoftBg, draw=SlateBox!75, dashed, text width=5.45cm] (thina) at (0,0) {
  {\bfseries\color{SlateBox}2B. Candidate A: Static T-HINA (Dowker)}\\[2pt]
  Episode $\times$ Behavior incidence $M^{(s)}$ \& Pruned HIN\\
  $\bullet$ Dowker 2-simplices $D_2$, integration $r_{\mathrm{int}} = D_2/T_1$\\
  $\bullet$ \textbf{Null:} Degree-preserving Curveball ($B{=}1{,}000$)\\
  \textcolor{CrimsonAcc}{\textbf{14-Code Result:}} Saturates ($D_2{=}115/120$, $\Delta\mathrm{AUC}{\approx}0$)
};

\node[box, fill=white, draw=NavyTitle, line width=0.95pt, text width=5.45cm, above=0.60cm of thina] (hina) {
  {\bfseries\color{NavyTitle}2A. HINA Methodological Foundation (Levels 1--3)}\\[2pt]
  $\bullet$ \textbf{L1 Individual:} \texttt{quantity} $Q(s)$, \texttt{diversity} $H(s)$\\
  $\bullet$ \textbf{L2 Dyadic:} \texttt{prune\_edges} ($\alpha{=}0.05$; $3{,}732$ edges)\\
  $\bullet$ \textbf{L3 Mesoscale:} \texttt{hina\_communities} (MDL, $K{=}6$)
};

\node[box, fill=AmberBg!65, draw=TealMain, line width=1.05pt, text width=5.45cm, below=0.60cm of thina] (tthina) {
  {\bfseries\color{TealMain}2C. Candidate B: Optional Fourth Layer (\texttt{TT-HINA})}\\[2pt]
  Recurrent transition digraph $G_\tau^{(s)}$ ($\tau{\ge}2$) \& bursts\\
  $\bullet$ \textbf{Sink--Source Asym.:} $I_{\mathrm{asym}} = \frac{S_{\mathrm{sink}}-S_{\mathrm{src}}}{S_{\mathrm{sink}}+S_{\mathrm{src}}}$\\
  $\bullet$ \textbf{Directed Flag \& GLMY:} $\mathrm{dFlag}_2$, $\beta_1^{\mathrm{path}}$, $r_{\mathrm{diam}}$\\
  $\bullet$ \textbf{Non-Markovian 2-Paths:} $r_{\mathrm{real}}, r_{A\to B\to A}, r_{\mathrm{H\to AI\to H}}$\\
  $\bullet$ \textbf{Null:} Sequence-order shuffle (fixes all 14 freqs)
};

\node[box, fill=SoftBg, text width=3.15cm, left=0.90cm of thina] (trace) {
  {\bfseries\color{NavyTitle}1. Heterogeneous Trace}\\[3pt]
  CoAuthor Keystrokes\\
  ($2.09\text{M rows} \to 164.7\text{k}$ bursts)\\[3pt]
  \textbf{Human ($V_{\mathrm{H}}$):} \texttt{compose}, \texttt{delete}, \texttt{reviseUser}, \texttt{cursor*}, \texttt{reflect}, \texttt{relocate}\\[2pt]
  \textbf{AI ($V_{\mathrm{AI}}$):} \texttt{seekSugg}, \texttt{hoverSugg}, \texttt{acceptSugg}, \texttt{dismissSugg}, \texttt{reopenSugg}, \texttt{reviseSugg}
};

\node[box, fill=SoftBg, draw=NavyTitle, line width=0.95pt, text width=3.60cm, right=0.90cm of thina] (out) {
  {\bfseries\color{NavyTitle}3. Complementary Integration}\\[3pt]
  $\bullet$ \textbf{Incremental Prediction:}\\
  Ownership AUC $0.844 \to \mathbf{0.881}$\\
  Genre AUC $0.590 \to \mathbf{0.628}$\\[3pt]
  $\bullet$ \textbf{With 14 Static Freqs:}\\
  AI Accept.\ LMM $\chi^2(7){=}\mathbf{88.14}$\\
  ($p = 2.98 \times 10^{-16}$)\\[3pt]
  $\bullet$ \textbf{Mesoscale Resolution:}\\
  Characterizes temporal substructure in MDL Cluster~3 ($n{=}842$) + matched probing
};

\coordinate (Lmid) at ($(trace.east)!0.48!(thina.west)$);
\coordinate (Rmid) at ($(thina.east)!0.48!(out.west)$);

\draw[arr] (trace.east) -- (Lmid) |- (hina.west);
\draw[arr, dashed] (trace.east) -- (thina.west);
\draw[arr, color=TealMain, line width=1.15pt] (trace.east) -- (Lmid) |- (tthina.west);
\draw[arr, dashed] (hina.south) -- (thina.north);

\draw[arr] (hina.east) -| (Rmid) |- ([yshift=0.85cm]out.west);
\draw[arr, color=TealMain, line width=1.15pt] (tthina.east) -| (Rmid) |- ([yshift=-0.85cm]out.west);

\end{tikzpicture}%
}
\caption{Conceptual architecture of static (\textbf{T-HINA}) and temporal (\textbf{TT-HINA}) higher-order extensions building on HINA~\citep{feng2025hina,feng2026hina}. In this compact 14-code vocabulary, static Dowker complexes saturate where HINA's dyadic pruning and MDL clustering already summarize static structure, whereas temporal directed topology characterizes complementary sequential regularities while holding static behavioral frequencies constant.}
\label{fig:architecture}
\end{figure}

\section{Mathematical Formulation}
\label{sec:math}

Figure~\ref{fig:architecture} illustrates the analytical framework. Let $\mathcal{S} = \{1, \dots, N\}$ index learning sessions nested within writers $\mathcal{W} = \{1, \dots, G\}$, and let $V_{\mathrm{beh}} = \{v_1, \dots, v_d\}$ ($d = 14$) denote the finite behavioral vocabulary partitioned into human writing/revision actions $V_{\mathrm{H}}$ and AI-interface/revision actions $V_{\mathrm{AI}}$ ($V_{\mathrm{beh}} = V_{\mathrm{H}} \sqcup V_{\mathrm{AI}}$).

\subsection{HINA as the Methodological Foundation}
Each session $s \in \mathcal{S}$ generates a run-length compressed sequence of behavioral bursts $\mathbf{x}^{(s)} = (x_1^{(s)}, x_2^{(s)}, \dots, x_{L_s}^{(s)})$ with $x_t^{(s)} \in V_{\mathrm{beh}}$ and $x_t^{(s)} \neq x_{t+1}^{(s)}$ for all $1 \le t < L_s$. Aggregating burst counts $c_{s,v} = |\{t : x_t^{(s)} = v\}|$ defines a weighted bipartite heterogeneous interaction network $G_{\mathrm{bip}} = (\mathcal{S} \cup V_{\mathrm{beh}}, E_{\mathrm{bip}}, C)$, where $(s, v) \in E_{\mathrm{bip}}$ iff $c_{s,v} > 0$. Dividing each session into relative temporal thirds ($\Phi = \{\text{Early}, \text{Mid}, \text{Late}\}$) similarly induces a tripartite network $G_{\mathrm{tri}}$ over $\mathcal{S} \times V_{\mathrm{beh}} \times \Phi$~\citep{feng2025hina,feng2026hina}.

Using the developers' \texttt{hina} Python package~\citep{feng2025hina}, the three-level HINA framework~\citep{feng2026hina} extracts:
\begin{enumerate}[leftmargin=1.8em,itemsep=2pt]
  \item \textbf{Individual Level (\texttt{quantity} and \texttt{diversity})}: Session interaction intensity is $Q(s) = \sum_{v \in V_{\mathrm{beh}}} c_{s,v} = L_s$, and interaction breadth is the Shannon entropy of empirical behavioral proportions $p_{s,v} = c_{s,v}/Q(s)$:
  \begin{equation}
    H(s) = -\sum_{v \in V_{\mathrm{beh}} : p_{s,v} > 0} p_{s,v} \ln p_{s,v}.
  \end{equation}
  \item \textbf{Dyadic Level (\texttt{prune\_edges})}: Statistical edge pruning evaluates each weighted bipartite edge $c_{s,v}$ against a null model at significance level $\alpha = 0.05$, yielding a sparse binary backbone $G_{\mathrm{pruned}} = (\mathcal{S} \cup V_{\mathrm{beh}}, E_{\mathrm{pruned}})$ and session pruned degree $k_{\mathrm{pruned}}(s) = \deg_{G_{\mathrm{pruned}}}(s)$.
  \item \textbf{Mesoscale Level (\texttt{hina\_communities})}: Nonparametric MDL community detection partitions $\mathcal{S}$ into $K$ latent profile clusters $z_{\mathrm{MDL}}(s) \in \{0, \dots, K-1\}$ by minimizing description length without pre-specifying $K$~\citep{feng2025hina,feng2026hina}.
\end{enumerate}

\subsection{Static Topological Extension (T-HINA: Dowker Complex and Curveball Null)}
To evaluate whether multi-way static co-occurrence provides incremental signal alongside HINA, we construct Dowker complexes~\citep{dowker1952homology,chowdhury2018dowker,yasutake2026beyond} at two scales: (a)~at the \emph{session level}, from the binary sentence-episode incidence matrix $M^{(s)} \in \{0,1\}^{m_s \times d}$, where $M^{(s)}_{e,v} = 1$ iff behavior $v$ occurs during sentence episode $e \in \{1, \dots, m_s\}$; and (b)~at the \emph{cohort level}, directly from HINA's statistically pruned bipartite backbone $M_{\mathrm{pruned}} \in \{0,1\}^{N \times d}$, where $(M_{\mathrm{pruned}})_{s,v} = 1 \iff (s,v) \in E_{\mathrm{pruned}}$.

\begin{definition}[Dowker Simplicial Complex and Multi-Way Integration Ratio]
Let $M \in \{0,1\}^{m \times d}$ be a binary incidence matrix between witnessing contexts (episodes or sessions) and behaviors $V_{\mathrm{beh}}$. The \emph{Dowker complex} $\mathrm{Dow}(M)$ on $V_{\mathrm{beh}}$ is the abstract simplicial complex whose $k$-simplices are subsets $\sigma = \{v_{i_0}, \dots, v_{i_k}\} \subseteq V_{\mathrm{beh}}$ witnessed simultaneously by at least one row:
\begin{equation}
  \sigma \in \mathrm{Dow}(M) \iff \exists\, r \in \{1, \dots, m\} \text{ such that } \prod_{v \in \sigma} M_{r,v} = 1.
\end{equation}
Let $T_1(M)$ denote the number of pairwise-connected triples (triangles in the 1-skeleton $\mathrm{Dow}_1(M)$) and $D_2(M) = |\mathrm{Dow}_2(M)|$ denote the number of filled Dowker 2-simplices (observed 3-way co-occurrences), with $H_{\mathrm{hollow}}(M) = T_1(M) - D_2(M)$ unfilled (hollow) 1-skeleton triangles~\citep{yasutake2026beyond}. Whenever $T_1(M) > 0$, the \emph{multi-way integration ratio} is
\begin{equation}
  r_{\mathrm{int}}(M) = \frac{D_2(M)}{T_1(M)} \in [0, 1].
\end{equation}
\end{definition}

To separate multi-way co-occurrence from row/column marginal density, we generate $B$ randomized binary matrices $\widetilde{M}^{(1)}, \dots, \widetilde{M}^{(B)}$ via the \emph{Curveball algorithm}~\citep{strona2014curveball}, an unbiased Markov chain Monte Carlo procedure that preserves exact row sums (episode breadths) and column sums (behavioral frequencies), yielding standardized scores $Z_{D_2}$ and $Z_{r_{\mathrm{int}}}$.

\begin{remark}[Combinatorial Saturation Under Compact Vocabularies]
\label{rem:saturation}
Unlike large folksonomy or lexical spaces ($d \sim 10^2\text{--}10^4$) where $\binom{d}{3}$ greatly exceeds the number of witnessed triples and $r_{\mathrm{int}} \ll 1$~\citep{yasutake2026beyond}, compact behavioral coding schemes ($d = 14$, $\binom{14}{3} = 364$) have small simplex capacity. When $m$ witnessing rows exhibit moderate row degrees and frequent core behaviors (such as \texttt{compose}, \texttt{delete}, and \texttt{seekSugg}), both observed matrices and degree-preserving Curveball surrogates fill nearly all 1-skeleton triangles ($r_{\mathrm{int}} \to 1$), leaving limited additional static variance beyond dyadic degree and entropy.
\end{remark}

\subsection{Temporal--Topological Extension (TT-HINA)}
Whereas T-HINA summarizes static co-occurrence within episodes or sessions, \textbf{TT-HINA} operates on the ordered burst trajectory $\mathbf{x}^{(s)} = (x_1^{(s)}, \dots, x_{L_s}^{(s)})$. Let $W^{(s)}_{uv} = |\{t \in \{1, \dots, L_s - 1\} : x_t^{(s)} = u,\, x_{t+1}^{(s)} = v\}|$ be the off-diagonal transition count matrix ($u \neq v$). Given a minimum edge-recurrence threshold $\tau \in \mathbb{N}_{\ge 1}$ ($\tau = 2$ in our primary specification, focusing on recurrent transitions), we define the binary session digraph $G_\tau^{(s)} = (V_{\mathrm{act}}^{(s)}, E_\tau^{(s)})$ with adjacency matrix $A^{(\tau)}_{uv} = \mathbb{I}(W^{(s)}_{uv} \ge \tau)$ and active vertex set $V_{\mathrm{act}}^{(s)} = \{u \in V_{\mathrm{beh}} : \deg^+_{G_\tau}(u) + \deg^-_{G_\tau}(u) > 0\}$. Let $c_{\mathrm{weak}}$ denote the number of weakly connected components of $G_\tau^{(s)}$ on $V_{\mathrm{act}}^{(s)}$; the undirected 1-skeleton cycle-space dimension is $C_{\mathrm{total}} = |E_\tau^{(s)}| - |V_{\mathrm{act}}^{(s)}| + c_{\mathrm{weak}}$.

TT-HINA extracts seven invariants spanning three complementary families:

\paragraph{1. Directed Dowker Sink--Source Asymmetry ($I_{\mathrm{asym}}$).}
Viewing $A^{(\tau)}$ as an asymmetric relation on $V_{\mathrm{beh}} \times V_{\mathrm{beh}}$~\citep{chowdhury2018dowker,yasutake2026directed}, a 3-subset $\{a, b, c\} \subset V_{\mathrm{beh}}$ forms a \emph{Dowker sink 2-simplex} if there exists a common target $y \in V_{\mathrm{beh}}$ with $a \to y, b \to y, c \to y \in E_\tau^{(s)}$ (many-to-one behavioral convergence), and dually forms a \emph{Dowker source 2-simplex} if there exists a common initiator $x \in V_{\mathrm{beh}}$ with $x \to a, x \to b, x \to c \in E_\tau^{(s)}$ (one-to-many behavioral branching). Letting $S_{\mathrm{sink}}$ and $S_{\mathrm{src}}$ denote the counts of sink and source 2-simplices on $G_\tau^{(s)}$, we define:
\begin{equation}
  I_{\mathrm{asym}}\bigl(G_\tau^{(s)}\bigr) = \frac{S_{\mathrm{sink}} - S_{\mathrm{src}}}{S_{\mathrm{sink}} + S_{\mathrm{src}} + \varepsilon}, \qquad \varepsilon = 10^{-9}.
\end{equation}
Positive $I_{\mathrm{asym}}$ indicates net multi-action convergence onto hub states, whereas negative $I_{\mathrm{asym}}$ reflects net branching from hub states.

\paragraph{2. Directed Flag Transitivity ($\mathrm{dFlag}_2$) and Regular GLMY Path Homology ($\beta_1^{\mathrm{path}}, r_{\mathrm{diam}}$).}
In the directed flag complex $dFl(G_\tau^{(s)})$~\citep{lutgehetmann2020flagser}, ordered 2-simplices correspond to transitive directed triples $(u, v, w)$ satisfying $(u,v), (v,w), (u,w) \in E_\tau^{(s)}$; we denote their total count by $\mathrm{dFlag}_2$. While $dFl$ captures feed-forward transitivity, directed workflows also exhibit alternative two-step pathways ($u \to v_0 \to w$ vs.\ $u \to v_1 \to w$ without shortcut $u \to w$, i.e., \emph{directed diamonds}) and multi-step feedback loops. To distinguish closed feed-forward/diamond structures from unclosed directed cycles, we compute regular \emph{Grigor'yan--Lin--Muranov--Yau (GLMY) path homology}~\citep{grigoryan2012path,chowdhury2018pph} over the prime finite field $\mathbb{F}_p$ ($p = 1{,}000{,}003$).

\begin{definition}[Regular GLMY First Path Betti Number and Diamond Closure]
Let $\mathcal{A}_1(G_\tau)$ be the $\mathbb{F}_p$-vector space spanned by directed edges $e_{uv}$ for $(u,v) \in E_\tau$, and $\mathcal{A}_2(G_\tau)$ be spanned by elementary regular allowed 2-paths $e_{uvw}$ with $(u,v), (v,w) \in E_\tau$ ($u \neq v, v \neq w$), modulo consecutive repetitions. Under the boundary operator $\partial_2(e_{uvw}) = e_{vw} - e_{uw} + e_{uv}$ (with $e_{uu} = 0$), the $\partial$-invariant 2-chain space $\Omega_2(G_\tau) = \{\omega \in \mathcal{A}_2 : \partial_2 \omega \in \mathcal{A}_1\}$ has image $\partial_2(\Omega_2)$ spanned by three families of 1-cycles:
\begin{enumerate}[label=(\alph*),leftmargin=2em,itemsep=1pt]
  \item \emph{Reciprocal digons}: $\partial_2(e_{uvu}) = e_{vu} + e_{uv}$ for mutual edges $u \leftrightarrow v$;
  \item \emph{Transitive triangles}: $\partial_2(e_{uvw}) = e_{vw} - e_{uw} + e_{uv}$ for $(u,v), (v,w), (u,w) \in E_\tau$;
  \item \emph{Directed diamonds}: $\partial_2(e_{uv_0 w} - e_{uvw}) = e_{uv_0} + e_{v_0 w} - e_{uv} - e_{vw}$ for pairs $(u,w) \notin E_\tau$ bridged by $m \ge 2$ distinct intermediates $v_0, v \in V_{\mathrm{beh}}$.
\end{enumerate}
Because $\dim \ker(\partial_1|_{\Omega_1}) = C_{\mathrm{total}}$, letting $r_{\mathrm{no\text{-}diam}}$ denote the $\mathbb{F}_p$-rank of generators (a)--(b) and $r_{\mathrm{full}}$ denote the $\mathbb{F}_p$-rank of (a)--(c), we obtain:
\begin{equation}
  \beta_1^{\mathrm{no\text{-}diam}} = C_{\mathrm{total}} - r_{\mathrm{no\text{-}diam}}, \qquad
  \beta_1^{\mathrm{path}} = C_{\mathrm{total}} - r_{\mathrm{full}}, \qquad
  r_{\mathrm{diam}} = \begin{cases}
    \dfrac{\beta_1^{\mathrm{no\text{-}diam}} - \beta_1^{\mathrm{path}}}{\beta_1^{\mathrm{no\text{-}diam}}}, & \beta_1^{\mathrm{no\text{-}diam}} > 0,\\[6pt]
    0, & \beta_1^{\mathrm{no\text{-}diam}} = 0.
  \end{cases}
\end{equation}
\end{definition}
Intuitively, $\beta_1^{\mathrm{path}}$ counts independent directed 1-cycles that remain unclosed by digons, transitive shortcuts, or parallel two-step diamonds, whereas $r_{\mathrm{diam}} \in [0, 1]$ quantifies the fraction of non-transitive cycle classes closed specifically by parallel alternative mediation pathways.

\paragraph{3. Non-Markovian 3-Burst Sequence Invariants ($r_{\mathrm{real}}, r_{A\to B\to A}, r_{\mathrm{H\to AI\to H}}$).}
Graph-level complexes aggregate transitions onto $G_\tau^{(s)}$ and can omit second-order sequential memory along the burst trajectory $\mathbf{x}^{(s)}$~\citep{lambiotte2019higher}. On the sequence of $L_s - 2$ consecutive 3-burst triples $\mathcal{T}_3^{(s)} = \{(x_t^{(s)}, x_{t+1}^{(s)}, x_{t+2}^{(s)}) : 1 \le t \le L_s - 2\}$ (where $x_t \neq x_{t+1}$ and $x_{t+1} \neq x_{t+2}$ by run-length compression), we compute:
\begin{align}
  r_{\mathrm{real}}\bigl(\mathbf{x}^{(s)}\bigr) &= \frac{\bigl|\{\text{distinct } (a,b,c) \in \mathcal{T}_3^{(s)}\}\bigr|}{\sum_{u,v,w \in V_{\mathrm{beh}}} A^{(1)}_{uv} A^{(1)}_{vw}}, \\[3pt]
  r_{A\to B\to A}\bigl(\mathbf{x}^{(s)}\bigr) &= \frac{1}{|\mathcal{T}_3^{(s)}|} \sum_{(a,b,c) \in \mathcal{T}_3^{(s)}} \mathbb{I}(a = c), \\[3pt]
  r_{\mathrm{H\to AI\to H}}\bigl(\mathbf{x}^{(s)}\bigr) &= \frac{1}{|\mathcal{T}_3^{(s)}|} \sum_{(a,b,c) \in \mathcal{T}_3^{(s)}} \mathbb{I}\bigl(a \in V_{\mathrm{H}} \,\wedge\, b \in V_{\mathrm{AI}} \,\wedge\, c \in V_{\mathrm{H}}\bigr).
\end{align}
Here $r_{\mathrm{real}}$ measures pathway concentration (what fraction of first-order-admissible 2-paths actually occur in 3-step transitions), $r_{A\to B\to A}$ captures immediate oscillatory return loops (such as \texttt{compose} $\to$ \texttt{delete} $\to$ \texttt{compose}), and $r_{\mathrm{H\to AI\to H}}$ draws on HINA's node-type heterogeneity to measure single-step AI mediation embedded between human actions relative to temporally segmented human/AI bouts.

\subsection{Within-Session Sequence-Shuffle Null Model and Discrete Tail Variance}
\label{sec:null_theory}
An important methodological requirement when evaluating temporal metrics is ensuring that they do not simply reflect static behavioral frequencies $c_{s,v}$. For each session $s$ and metric $f \in \{I_{\mathrm{asym}}, \mathrm{dFlag}_2, \beta_1^{\mathrm{path}}, r_{\mathrm{diam}}, r_{\mathrm{real}}, r_{A\to B\to A}, r_{\mathrm{H\to AI\to H}}\}$, we draw $B$ uniform random permutations $\pi_1, \dots, \pi_B \in \mathfrak{S}_{L_s}$ of $\mathbf{x}^{(s)}$ (re-evaluating $f$ on $\mathbf{x}^{(s)}_{\pi_b}$, which preserves total length $L_s$ and all $14$ marginal counts $c_{s,v}$ identically) and compute:
\begin{equation}
  Z_f^{(s)} = \begin{cases}
    \dfrac{f(\mathbf{x}^{(s)}) - \hat{\mu}_B}{\hat{\sigma}_B}, & \hat{\sigma}_B \ge 10^{-12},\\[6pt]
    0, & \hat{\sigma}_B < 10^{-12},
  \end{cases}
  \qquad
  p_f^{(s)} = \min\!\left(1,\, \frac{2\bigl(\min(k_{\ge}, k_{\le}) + 1\bigr)}{B + 1}\right),
\end{equation}
where $\hat{\mu}_B, \hat{\sigma}_B$ are the sample mean and standard deviation over $\{f(\mathbf{x}^{(s)}_{\pi_b})\}_{b=1}^B$, and $k_{\ge}, k_{\le}$ count null replicates $\ge$ or $\le f(\mathbf{x}^{(s)})$. Because run-length compression of accidental adjacent duplicates after permutation can slightly reduce effective edge counts under the null when a single behavior predominates, empirical multi-covariate controls (Section~\ref{sec:eval_protocol}) provide an essential second safeguard.

\begin{proposition}[Rare-Event Variance Scaling of Discrete Topological $Z$-Scores]
\label{prop:tail}
Suppose an integer-valued topological invariant $f \ge 0$ (such as $\beta_1^{\mathrm{path}}$) takes a positive observed value $f_{\mathrm{obs}} \ge 1$ on session $s$, while under uniform sequence permutation $\Pr(f(\mathbf{x}_\pi) > 0) = q_s \ll 1$ with typical nonzero value $1$. For finite $B$:
\begin{enumerate}[label=(\roman*),leftmargin=2em,itemsep=1pt]
  \item With probability $(1 - q_s)^B \approx e^{-B q_s}$, all $B$ null draws equal $0$, yielding $\hat{\sigma}_B = 0$ and $Z_f^{(s)} = 0$;
  \item Whenever exactly $r \ge 1$ null draws equal $1$ ($r \ll B$), $\hat{\sigma}_B = \sqrt{\frac{r(B-r)}{B(B-1)}} \approx \sqrt{r/B}$, so $Z_f^{(s)} \approx f_{\mathrm{obs}}\sqrt{B/r} = O(\sqrt{B})$.
\end{enumerate}
Consequently, increasing $B$ (e.g., from $1{,}000$ to $10{,}000$) leaves smooth continuous-density $Z$-scores virtually unchanged ($r \approx 1$), while converting borderline zero-variance sessions ($10^{-4} \lesssim q_s \lesssim 10^{-3}$) into large positive $Z$-scores of magnitude $\sim \sqrt{B}$. Bounding extreme tails via Winsorization ($\widetilde{Z}_f = \operatorname{clip}(Z_f, -M, M)$, e.g., $M = 10$) or rank statistics stabilizes finite-sample variance while preserving directional signal.
\end{proposition}

\section{Data and Leakage-Free Evaluation Protocol}
\label{sec:eval_protocol}

\subsection{CoAuthor Corpus and Behavioral Burst Representation}
We analyze the public CoAuthor dataset~\citep{lee2022coauthor} annotated with the 14-code evidence-centered writing behavior taxonomy of Cheng et al.~\citep{cheng2024evidence} (\texttt{ena\_all\_new\_v2.csv}, comprising $2{,}093{,}003$ raw keystroke-level rows across $1{,}435$ sessions by $60$ recruited writers). Following deterministic timestamp ordering and priority resolution when multiple binary indicators fire simultaneously on an interface event (prioritizing explicit AI-suggestion boundary actions over background cursor/keystroke flags), consecutive identical behavioral codes within each session are run-length compressed into $164{,}694$ behavioral bursts ($12.7\times$ compression) across $44{,}697$ sentence episodes. Retaining sessions with $L_s \ge 5$ bursts excludes a single $2$-burst fragment and yields $N = 1{,}434$ analysis sessions across all $60$ writers (mean $114.8 \pm 48.8$ bursts, median $110$, IQR $79$--$143$; mean $31.1 \pm 14.0$ sentence episodes and $8.68 \pm 2.08$ unique codes per session). Table~\ref{tab:vocab} lists all 14 behavioral codes, their functional domains, and corpus-wide burst frequencies.

\begin{table}[t]
\centering
\caption{Behavioral coding vocabulary ($d = 14$ codes from Cheng et al.~\citep{cheng2024evidence} on CoAuthor~\citep{lee2022coauthor}), heterogeneous node-set assignment ($V_{\mathrm{H}}$ vs.\ $V_{\mathrm{AI}}$), and run-length compressed burst counts across the corpus.}
\label{tab:vocab}
\small
\setlength{\tabcolsep}{5.2pt}
\begin{tabular}{@{}lllr r@{}}
\toprule
\textbf{Partition} & \textbf{Functional Subdomain} & \textbf{Behavioral Code} & \textbf{Burst Count} & \textbf{Share (\%)} \\
\midrule
\multirow{8}{*}{Human ($V_{\mathrm{H}}$)}
  & Human Text Production & \texttt{compose}      & 57,648 & 35.00 \\
  & Human Text Deletion   & \texttt{delete}       & 45,577 & 27.67 \\
  & Navigation / Review   & \texttt{cursorBwd}    &  7,929 &  4.81 \\
  & Navigation / Review   & \texttt{cursorFwd}    &  7,430 &  4.51 \\
  & Self-Revision         & \texttt{reviseUser}   &  6,512 &  3.95 \\
  & Selection / Inspection& \texttt{cursorSelect} &  5,739 &  3.48 \\
  & Pause / Reflection    & \texttt{reflect}      &    397 &  0.24 \\
  & Structural Reordering & \texttt{relocate}     &     87 &  0.05 \\
\midrule
\multirow{6}{*}{AI-Mediated ($V_{\mathrm{AI}}$)}
  & AI Query Initiation   & \texttt{seekSugg}     & 16,449 &  9.99 \\
  & AI Output Acceptance  & \texttt{acceptSugg}   & 10,138 &  6.16 \\
  & Post-AI Text Revision & \texttt{reviseSugg}   &  3,503 &  2.13 \\
  & Candidate Inspection  & \texttt{hoverSugg}    &  2,333 &  1.42 \\
  & Candidate Rejection   & \texttt{dismissSugg}  &    938 &  0.57 \\
  & Dropdown Re-opening   & \texttt{reopenSugg}   &     14 &  0.01 \\
\midrule
\textbf{Total} & \multicolumn{2}{l}{All 14 Behavioral Burst Codes ($N = 1{,}434$ sessions, 60 writers)} & \textbf{164,694} & \textbf{100.00} \\
\bottomrule
\end{tabular}
\end{table}

Each session is linked to four benchmark condition and process-outcome variables from CoAuthor metadata~\citep{lee2022coauthor,cheng2024evidence}:
\begin{enumerate}[leftmargin=1.8em,itemsep=2pt]
  \item \textbf{Authorship Ownership (\texttt{ownershipMetadata})}: binary categorization into human-dominant (\emph{user}-led, $n = 703$) versus AI-collaborative (\emph{api}-led, $n = 731$) sessions;
  \item \textbf{Writing Genre (\texttt{genre})}: \emph{creative} fiction prompts ($n = 820$) versus \emph{argumentative} essay prompts ($n = 614$);
  \item \textbf{Human Authorship Share (\texttt{written\_by\_human})}: continuous percentage of final document characters authored directly by the human writer (mean $73.0\% \pm 18.1\%$, median $77.0\%$, IQR $63.0\%$--$86.0\%$);
  \item \textbf{AI Suggestion Acceptance Rate (\texttt{perc\_selected})}: continuous percentage of requested AI suggestion batches from which a candidate continuation was accepted.
\end{enumerate}
An exploratory post-session survey subset ($n = 40$ sessions) additionally records writer \texttt{satisfaction}, \texttt{confidence}, and perceived \texttt{ownershipSurvey}.

\subsection{Leakage-Free Statistical Modeling Hierarchy}
Because $60$ writers contributed an average of $23.9$ sessions each, random train--test splits would leak writer-specific typing and querying habits across folds, while ordinary least-squares regression violates independence due to within-writer clustering. We enforce writer-level grouping across all predictive and inferential tests:

\paragraph{Binary Classification (Grouped Cross-Validation + Cluster Bootstrap).}
For Ownership (\emph{user} vs.\ \emph{api}) and Genre (\emph{creative} vs.\ \emph{argumentative}), we generate out-of-fold probability predictions via 5-fold \texttt{Stratified\allowbreak GroupKFold} grouped by \texttt{worker\_id}, using standardized features and L2-penalized logistic regression ($C = 1.0$). To test pairwise $\Delta\mathrm{AUC}$ while accounting for within-writer dependence, we apply a \emph{worker-clustered bootstrap} ($B_{\mathrm{boot}} = 2{,}000$, resampling entire \texttt{worker\_id} clusters with replacement) to compute 95\% confidence intervals and two-sided empirical $p$-values.

\paragraph{Continuous Outcomes (Exact Maximum-Likelihood Random-Intercept LMMs).}
For \texttt{written\_\allowbreak by\_\allowbreak human} and \texttt{perc\_\allowbreak selected}, we estimate nested linear mixed models with a random intercept per writer ($u_g \sim \mathcal{N}(0, \sigma_u^2)$ for $g \in \mathcal{W}$, $\varepsilon_{gs} \sim \mathcal{N}(0, \sigma_e^2)$) via exact profile maximum likelihood (ML). Model comparisons use nested likelihood ratio tests ($\mathrm{LRT}\ \chi^2 = 2(\ell_{\mathrm{full}} - \ell_{\mathrm{base}})$), Akaike/Bayesian information criteria (AIC, BIC), intraclass correlation ($\mathrm{ICC} = \sigma_u^2/(\sigma_u^2 + \sigma_e^2)$), and Nakagawa and Schielzeth's~\citep{nakagawa2013r2} marginal $R^2_m$ (variance explained by fixed effects) and conditional $R^2_c$ (fixed plus writer random effects).

\paragraph{Six Nested Model Specifications (Including a 14-Frequency Static Control).}
Across both modeling frameworks, we compare:
\begin{itemize}[leftmargin=1.6em,itemsep=2pt]
  \item \textbf{M1 / L1 (HINA Baseline)}: \texttt{hina\_quantity}, \texttt{hina\_diversity}, \texttt{hina\_pruned\_deg}, and MDL cluster indicators (\texttt{mdl\_c\_*});
  \item \textbf{M2 / L2 (HINA + Static T-HINA)}: M1/L1 plus $Z_{\mathrm{dowker\_r\_int}}$ and $Z_{\mathrm{dowker\_D2}}$ ($+2$ df);
  \item \textbf{M3 / L3 (HINA + Temporal TT-HINA)}: M1/L1 plus all $7$ TT-HINA $Z$-scores ($Z_{I_{\mathrm{asym}}}$, $Z_{\mathrm{dFlag}_2}$, $Z_{\beta_1^{\mathrm{path}}}$, $Z_{r_{\mathrm{diam}}}$, $Z_{\mathrm{real}}$, $Z_{A\to B\to A}$, $Z_{\mathrm{H\to AI\to H}}$; $+7$ df);
  \item \textbf{M4 (TT-HINA Only)}: only the $7$ null-normalized TT-HINA $Z$-scores, evaluating TT-HINA without HINA's static summaries;
  \item \textbf{M1b / L1b (HINA + All 14 Action Proportions)}: M1/L1 augmented with the complete vector of session-level behavioral proportions $\{p_{s,v}\}_{v \in V_{\mathrm{beh}}}$ (dropping collinear reference \texttt{freq\_compose} in exact ML LMMs);
  \item \textbf{M3b / L3b (HINA + 14 Action Proportions + TT-HINA)}: M1b/L1b plus the $7$ TT-HINA $Z$-scores ($+7$ df), evaluating whether sequential topology explains additional variance beyond all 14 static marginal proportions.
\end{itemize}

\section{Empirical Results}
\label{sec:results}

\subsection{HINA Foundation and Cohort-Wide Null Deviations}
Applying HINA's three-level workflow via the \texttt{hina} package~\citep{feng2025hina} constructs a session $\times$ behavior bipartite HIN with $12{,}451$ raw edges ($8.68$ unique behaviors per session on average). Dyadic edge pruning (\texttt{prune\_edges} at $\alpha = 0.05$) retains $3{,}732$ statistically significant edges ($30.0\%$), and nonparametric MDL community detection (\texttt{hina\_communities}) identifies $K = 6$ bipartite session clusters (and $K = 8$ clusters on the tripartite session $\times$ behavior $\times$ phase network).

Evaluating static T-HINA directly on HINA's pruned cohort backbone $M_{\mathrm{pruned}}$ is consistent with Remark~\ref{rem:saturation}: out of $T_1 = 120$ pairwise-connected behavioral triples, $D_2 = 115$ are filled as Dowker 2-simplices ($H_{\mathrm{hollow}} = 5$), yielding a near-ceiling integration ratio $r_{\mathrm{int}} = 0.9583$ that does not depart from degree-preserving Curveball expectations ($Z_{r_{\mathrm{int}}} = +0.073$, $p = 0.879$). At the session level (Table~\ref{tab:bivariate}), episode-level Dowker metrics exhibit modest aggregate shifts ($Z_{r_{\mathrm{int}}}$ mean $+0.362$, $|Z| > 1.96$ in $11.1\%$ of sessions) and no significant contrasts across ownership ($p = 0.367$) or genre ($p = 0.118$).

\begin{table}[t]
\centering
\caption{Cohort-wide null deviations ($N = 1{,}434$, $B = 1{,}000$, $\tau = 2$; Wilcoxon signed-rank test vs.\ $Z = 0$) and bivariate effect sizes across CoAuthor conditions and continuous outcomes ($^{*}p < .05$, $^{**}p < .01$, $^{***}p < .001$).}
\label{tab:bivariate}
\footnotesize
\setlength{\tabcolsep}{4.5pt}
\resizebox{\textwidth}{!}{%
\begin{tabular}{@{}ll rrr rrrr@{}}
\toprule
& & \multicolumn{3}{c}{\textbf{Null Deviation ($B = 1{,}000$)}} & \multicolumn{2}{c}{\textbf{Cliff's $\delta$}} & \multicolumn{2}{c}{\textbf{Spearman $\rho$}} \\
\cmidrule(lr){3-5}\cmidrule(lr){6-7}\cmidrule(lr){8-9}
\textbf{Layer} & \textbf{Metric} & Mean $Z$ & SD $Z$ & $|Z|{>}1.96$ & Ownership & Genre & Human \% & AI Accept. \\
\midrule
\multirow{3}{*}{HINA}
  & \texttt{hina\_quantity}   & ---      & ---    & ---     & $-0.057$         & $+0.155^{***}$ & $-0.090^{***}$ & $+0.065^{*}$   \\
  & \texttt{hina\_diversity}  & ---      & ---    & ---     & $-0.551^{***}$   & $-0.023$       & $-0.566^{***}$ & $+0.101^{***}$ \\
  & \texttt{hina\_pruned\_deg}& ---      & ---    & ---     & $-0.385^{***}$   & $+0.098^{***}$ & $-0.407^{***}$ & $+0.094^{***}$ \\
\midrule
\multirow{2}{*}{Static T-HINA}
  & $Z_{r_{\mathrm{int}}}$ (Dowker) & $+0.362$ & $1.252$ & $11.1\%$ & $-0.028$   & $-0.048$       & $-0.080^{**}$  & $+0.038$       \\
  & $Z_{D_2}$ (Dowker)              & $-0.768$ & $1.456$ & $19.9\%$ & $+0.021$   & $+0.010$       & $+0.041$       & $-0.036$       \\
\midrule
\multirow{7}{*}{Temporal TT-HINA}
  & $Z_{I_{\mathrm{asym}}}$ (Sink--Src) & $+1.131$ & $8.558$  & $28.7\%$ & $-0.174^{***}$ & $+0.163^{***}$ & $-0.146^{***}$ & $-0.003$       \\
  & $Z_{\mathrm{dFlag}_2}$ (Transitive) & $-2.747$ & $2.528$  & $67.3\%$ & $+0.336^{***}$ & $-0.195^{***}$ & $+0.354^{***}$ & $-0.112^{***}$ \\
  & $Z_{\beta_1^{\mathrm{path}}}$ (GLMY)& $+5.806$ & $10.155$ & $43.3\%$ & $-0.001$       & $+0.039$       & $+0.004$       & $+0.142^{***}$ \\
  & $Z_{r_{\mathrm{diam}}}$ (Diamond)   & $+0.441$ & $1.874$  & $9.8\%$  & $+0.150^{***}$ & $+0.021$       & $+0.179^{***}$ & $-0.058^{*}$   \\
  & $Z_{\mathrm{real}}$ (2-Path Real.)  & $+5.752$ & $2.882$  & $93.0\%$ & $-0.292^{***}$ & $-0.033$       & $-0.300^{***}$ & $+0.127^{***}$ \\
  & $Z_{A\to B\to A}$ (Local Return)    & $+4.150$ & $2.329$  & $84.1\%$ & $+0.154^{***}$ & $+0.143^{***}$ & $+0.077^{**}$  & $-0.026$       \\
  & $Z_{\mathrm{H\to AI\to H}}$ (Mediat.)& $-3.538$& $1.365$  & $90.7\%$ & $+0.055$       & $-0.330^{***}$ & $+0.059^{*}$   & $-0.252^{***}$ \\
\bottomrule
\end{tabular}%
}
\end{table}

By contrast, burst trajectories depart substantially from within-session temporal-order nulls across all seven TT-HINA invariants (Table~\ref{tab:bivariate}; Wilcoxon $p < 10^{-12}$ for all, and $p < 10^{-81}$ for five metrics):
\begin{itemize}[leftmargin=1.6em,itemsep=2pt]
  \item \textbf{Pathway Concentration and Local Return Loops}: Observed 2-path realization ($Z_{\mathrm{real}}$ mean $+5.752$, $|Z|>1.96$ in $93.0\%$ of sessions) and immediate $A \to B \to A$ return loops ($Z_{A\to B\to A}$ mean $+4.150$, $84.1\%$) are elevated relative to random orderings, while transitive shortcuts occur less frequently than under random permutations ($Z_{\mathrm{dFlag}_2}$ mean $-2.747$, $67.3\%$).
  \item \textbf{Unclosed GLMY Cycles}: Nearly half of all sessions ($43.3\%$) exhibit more unclosed GLMY directed 1-cycles than expected under random shuffling ($Z_{\beta_1^{\mathrm{path}}}$ mean $+5.806$, $p = 1.88 \times 10^{-82}$).
  \item \textbf{Bout Segmentation of Human and AI Actions}: Single-step heterogeneous mediation $Z_{\mathrm{H\to AI\to H}}$ is markedly negative across the cohort (mean $-3.538$, $|Z| > 1.96$ in $90.7\%$ of sessions, $p = 1.02 \times 10^{-229}$). This indicates that human writing/revision bursts and AI querying/inspection/acceptance bursts are temporally segmented into multi-step bouts rather than interleaved randomly one step at a time.
\end{itemize}

\begin{figure}[t]
\centering
\includegraphics[width=\textwidth]{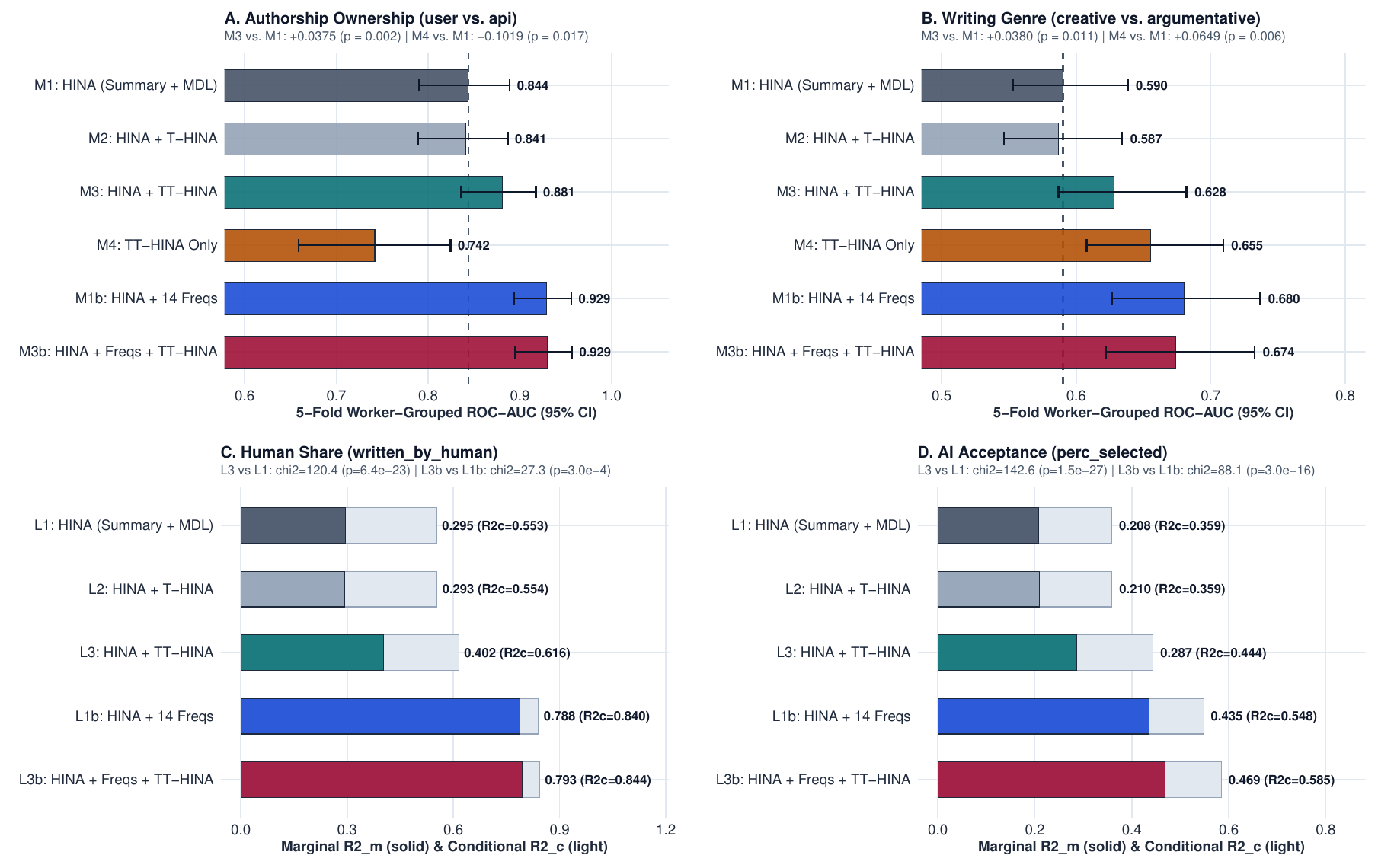}
\caption{Incremental validity of static T-HINA and temporal TT-HINA relative to HINA across binary classification tasks (\textbf{A}, \textbf{B}: 5-fold writer-grouped ROC-AUC with 95\% worker-clustered bootstrap CIs) and continuous co-writing outcomes (\textbf{C}, \textbf{D}: Nakagawa marginal $R^2_m$ and conditional $R^2_c$ from exact ML random-intercept LMMs). Static T-HINA (M2/L2) yields no incremental gain over HINA (M1/L1), whereas integrating TT-HINA with HINA (M3/L3) improves performance and explains additional variance in AI acceptance even when controlling for all 14 static behavioral proportions (L3b vs.\ L1b).}
\label{fig:incremental}
\end{figure}

\subsection{RQ1 \& RQ2: Complementary Incremental Validity}
Table~\ref{tab:incremental} and Figure~\ref{fig:incremental} summarize the nested model comparisons across all four outcomes. Two main findings address RQ1 and RQ2:

\paragraph{1. Static T-HINA Saturates, While HINA and Temporal TT-HINA Provide Complementary Gains.}
Adding static Dowker features (M2/L2) to HINA (M1/L1) yields no incremental gain on either Ownership ($\Delta\mathrm{AUC} = -0.0026$) or Genre ($\Delta\mathrm{AUC} = -0.0036$, $p = 0.435$), with non-significant LMM likelihood ratio tests on both \texttt{written\_by\_human} ($\chi^2(2) = 3.39$, $p = 0.184$) and \texttt{perc\_selected} ($\chi^2(2) = 1.40$, $p = 0.496$).

Integrating temporal TT-HINA with HINA (M3/L3), by contrast, provides consistent complementary improvements. On Ownership, HINA alone achieves high discrimination ($\mathrm{M1} = 0.8437$, reflecting \texttt{hina\_diversity} Cliff's $\delta = -0.551$ and MDL profiles) and outperforms null-normalized TT-HINA alone ($\mathrm{M4} = 0.7418$, $\Delta = -0.1019$, $p = 0.017$), supporting a complementary rather than replacement role for TT-HINA. Combining both in M3 raises out-of-fold ROC-AUC to $\mathbf{0.8812}$ ($\Delta\mathrm{AUC} = +0.0375$, 95\% cluster-bootstrap CI $[+0.0137, +0.0648]$, $p = 0.002$). On Genre---where HINA diversity is balanced across creative and argumentative essays ($1.612$ vs.\ $1.616$, $p = 0.454$)---integrating TT-HINA raises AUC from $0.5902$ to $0.6282$ ($\Delta\mathrm{AUC} = +0.0380$, 95\% CI $[+0.0098, +0.0673]$, $p = 0.011$), while TT-HINA alone reaches $0.6551$ ($\Delta\mathrm{AUC} = +0.0649$, $p = 0.006$), reflecting more pronounced AI bout clustering in creative writing ($Z_{\mathrm{H\to AI\to H}}$ $\delta = -0.330$, $p = 1.07 \times 10^{-26}$). In exact ML LMMs, adding TT-HINA to HINA (L3 vs.\ L1) increases marginal $R^2_m$ by $+0.1070$ for \texttt{written\_by\_human} ($0.295 \to 0.402$, $\chi^2(7) = 120.36$, $p = 6.44 \times 10^{-23}$, $\Delta\mathrm{AIC} = -106.36$) and by $+0.0788$ for \texttt{perc\_selected} ($0.208 \to 0.287$, $\chi^2(7) = 142.56$, $p = 1.48 \times 10^{-27}$, $\Delta\mathrm{AIC} = -128.56$).

\begin{table}[t]
\centering
\caption{Incremental validity of static T-HINA and temporal TT-HINA relative to HINA, including a control with all 14 static action proportions ($N = 1{,}434$, 60 writers). Binary tasks use 5-fold \texttt{StratifiedGroupKFold} by \texttt{worker\_id} with worker-clustered bootstrap ($B_{\mathrm{boot}} = 2{,}000$, two-sided $p$); continuous outcomes use exact ML random-intercept LMMs with nested LRT $\chi^2$, Nakagawa $R^2_m / R^2_c$, and AIC.}
\label{tab:incremental}
\footnotesize
\setlength{\tabcolsep}{4.0pt}
\resizebox{\textwidth}{!}{%
\begin{tabular}{@{}l cc cc ccc ccc@{}}
\toprule
& \multicolumn{2}{c}{\textbf{Ownership}} & \multicolumn{2}{c}{\textbf{Genre}} & \multicolumn{3}{c}{\textbf{\texttt{written\_by\_human}}} & \multicolumn{3}{c}{\textbf{\texttt{perc\_selected} (AI Accept.)}} \\
\cmidrule(lr){2-3}\cmidrule(lr){4-5}\cmidrule(lr){6-8}\cmidrule(lr){9-11}
\textbf{Model} & AUC & $\Delta\mathrm{AUC}$ ($p$) & AUC & $\Delta\mathrm{AUC}$ ($p$) & $R^2_m / R^2_c$ & $\Delta\mathrm{AIC}$ & LRT $p$ & $R^2_m / R^2_c$ & $\Delta\mathrm{AIC}$ & LRT $\chi^2(df), p$ \\
\midrule
\textbf{M1/L1}: HINA & .8437 & --- & .5902 & --- & .295/.553 & --- & --- & .208/.359 & --- & --- \\
\textbf{M2/L2}: +T-HINA & .8412 & $-.0026$ (.003) & .5866 & $-.0036$ (.435) & .293/.554 & $+0.6$ & .184 & .210/.359 & $+2.6$ & $1.40(2)$, .496 \\
\textbf{M3/L3}: +TT-HINA & \textbf{.8812} & \textbf{$+.0375$ (.002)} & .6282 & \textbf{$+.0380$ (.011)} & \textbf{.402/.616} & $\mathbf{-106.4}$ & $\mathbf{6.4{\times}10^{-23}}$ & \textbf{.287/.444} & $\mathbf{-128.6}$ & $\mathbf{142.6(7), 1.5{\times}10^{-27}}$ \\
\textbf{M4}: TT-HINA Only & .7418 & $-.1019$ (.017) & \textbf{.6551} & \textbf{$+.0649$ (.006)} & --- & --- & --- & --- & --- & --- \\
\midrule
\textbf{M1b/L1b}: +14 Freqs & .9291 & --- & .6804 & --- & .788/.840 & --- & --- & .435/.548 & --- & --- \\
\textbf{M3b/L3b}: +Freqs+TT & .9295 & $+.0004$ (.646) & .6742 & $-.0062$ (.657) & \textbf{.793/.844} & $\mathbf{-13.3}$ & $\mathbf{3.0{\times}10^{-4}}$ & \textbf{.469/.585} & $\mathbf{-74.1}$ & $\mathbf{88.1(7), 3.0{\times}10^{-16}}$ \\
\bottomrule
\end{tabular}%
}
\end{table}

\begin{figure}[t]
\centering
\includegraphics[width=\textwidth]{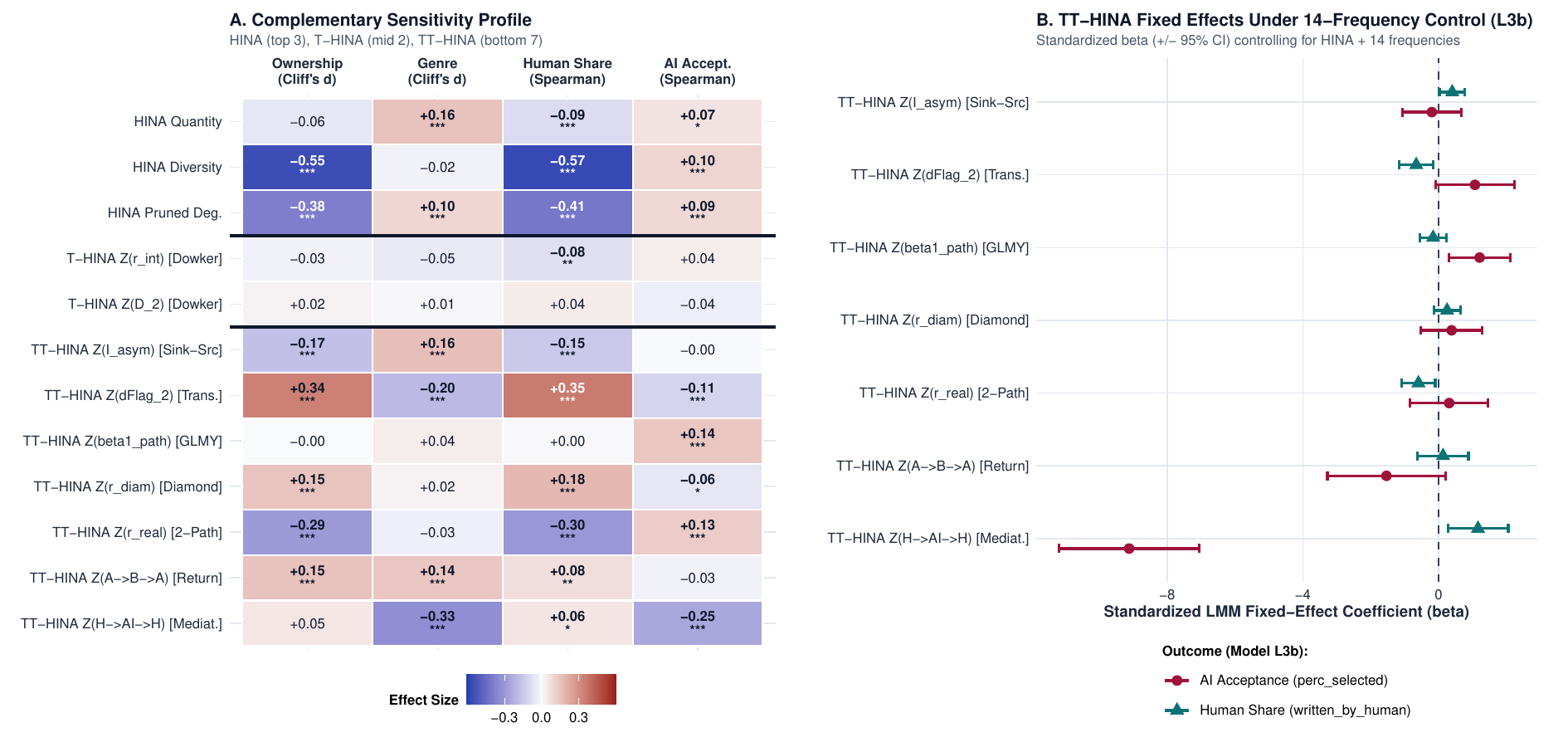}
\caption{Complementary sensitivity profile across metrics and outcomes. \textbf{A}: Bivariate effect-size matrix across HINA, static T-HINA, and temporal TT-HINA for all four CoAuthor variables. \textbf{B}: Standardized LMM fixed-effect estimates ($\beta_{\mathrm{std}} \pm 95\%$ CI) for TT-HINA inside the 14-frequency control model L3b.}
\label{fig:landscape}
\end{figure}

\paragraph{2. Additional Explanatory Variance Beyond All 14 Static Action Proportions (L3b vs.\ L1b).}
When all 14 individual behavioral proportions $\{p_{s,v}\}$ are included as predictors (M1b/L1b), binary classification approaches its static ceiling ($\mathrm{M1b} = 0.9291$ on Ownership, as thresholded \texttt{ownershipMetadata} closely tracks static \texttt{compose}/\texttt{acceptSugg} ratios). Notably, however, for \emph{continuous} process outcomes, temporal TT-HINA explains significant additional variance beyond HINA and all 14 static frequencies:
\begin{itemize}[leftmargin=1.6em,itemsep=2pt]
  \item For \texttt{written\_by\_human} (L3b vs.\ L1b), adding TT-HINA improves model fit ($\mathrm{LRT}\ \chi^2(7) = 27.26$, $p = 2.99 \times 10^{-4}$, $\Delta\mathrm{AIC} = -13.26$, $R^2_m: 0.7880 \to 0.7933$), with four TT-HINA predictors reaching statistical significance inside L3b (Table~\ref{tab:fixed_effects}): $Z_{\mathrm{dFlag}_2}$ ($\beta = -0.657, p = 0.0098$), $Z_{\mathrm{H\to AI\to H}}$ ($\beta = +1.164, p = 0.0102$), $Z_{\mathrm{real}}$ ($\beta = -0.592, p = 0.0189$), and $Z_{I_{\mathrm{asym}}}$ ($\beta = +0.403, p = 0.0344$).
  \item For AI suggestion acceptance \texttt{perc\_selected} (L3b vs.\ L1b), TT-HINA provides substantial additional explanatory power ($\mathrm{LRT}\ \chi^2(7) = 88.14$, $p = 2.98 \times 10^{-16}$, $\Delta\mathrm{AIC} = -74.14$, $\Delta\mathrm{BIC} = -37.26$, raising $R^2_m$ from $0.4352$ to $0.4686$ and $R^2_c$ from $0.5482$ to $0.5847$). Inside L3b (Table~\ref{tab:fixed_effects} and Figure~\ref{fig:landscape}B), more pronounced temporal bout segmentation (lower $Z_{\mathrm{H\to AI\to H}}$, $\beta = -9.120$, $z = -8.66$, $p < 10^{-15}$) and higher unclosed GLMY path cycles ($Z_{\beta_1^{\mathrm{path}}}$, $\beta = +1.212$, $z = +2.64$, $p = 0.0083$) remain independently associated with higher AI acceptance rates among sessions sharing identical static query, hover, dismiss, and accept proportions.
\end{itemize}

\begin{table}[t]
\centering
\caption{Standardized fixed-effect coefficients ($\beta_{\mathrm{std}}$, SE, Wald $z$, two-sided $p$) for the seven TT-HINA invariants inside exact ML random-intercept LMMs: \textbf{L3} (controlling for HINA summaries and MDL clusters) and \textbf{L3b} (additionally controlling for all 14 static behavioral proportions).}
\label{tab:fixed_effects}
\footnotesize
\setlength{\tabcolsep}{4.5pt}
\resizebox{\textwidth}{!}{%
\begin{tabular}{@{}l rrr rrr rrr rrr@{}}
\toprule
& \multicolumn{6}{c}{\textbf{Outcome: \texttt{written\_by\_human} (\%)}} & \multicolumn{6}{c}{\textbf{Outcome: \texttt{perc\_selected} (AI Acceptance \%)}} \\
\cmidrule(lr){2-7}\cmidrule(lr){8-13}
& \multicolumn{3}{c}{\textbf{Model L3 (HINA + TT)}} & \multicolumn{3}{c}{\textbf{Model L3b (+14 Freqs)}} & \multicolumn{3}{c}{\textbf{Model L3 (HINA + TT)}} & \multicolumn{3}{c}{\textbf{Model L3b (+14 Freqs)}} \\
\cmidrule(lr){2-4}\cmidrule(lr){5-7}\cmidrule(lr){8-10}\cmidrule(lr){11-13}
\textbf{TT-HINA Term} & $\beta_{\mathrm{std}}$ & $z$ & $p$ & $\beta_{\mathrm{std}}$ & $z$ & $p$ & $\beta_{\mathrm{std}}$ & $z$ & $p$ & $\beta_{\mathrm{std}}$ & $z$ & $p$ \\
\midrule
$Z_{I_{\mathrm{asym}}}$      & $+0.053$ & $+0.19$ & .852 & $\mathbf{+0.403}$ & $\mathbf{+2.12}$ & $\mathbf{.034}$ & $+0.572$ & $+1.12$ & .262 & $-0.198$ & $-0.45$ & .656 \\
$Z_{\mathrm{dFlag}_2}$       & $\mathbf{+1.772}$ & $\mathbf{+4.81}$ & $\mathbf{{<}.001}$ & $\mathbf{-0.657}$ & $\mathbf{-2.58}$ & $\mathbf{.010}$ & $+0.038$ & $+0.06$ & .953 & $+1.073$ & $+1.81$ & .070 \\
$Z_{\beta_1^{\mathrm{path}}}$& $-0.110$ & $-0.37$ & .711 & $-0.158$ & $-0.80$ & .423 & $\mathbf{+1.477}$ & $\mathbf{+2.79}$ & $\mathbf{.005}$ & $\mathbf{+1.212}$ & $\mathbf{+2.64}$ & $\mathbf{.008}$ \\
$Z_{r_{\mathrm{diam}}}$      & $+0.454$ & $+1.51$ & .130 & $+0.251$ & $+1.26$ & .206 & $-0.216$ & $-0.40$ & .686 & $+0.385$ & $+0.83$ & .405 \\
$Z_{\mathrm{real}}$          & $\mathbf{-0.772}$ & $\mathbf{-2.14}$ & $\mathbf{.032}$ & $\mathbf{-0.592}$ & $\mathbf{-2.35}$ & $\mathbf{.019}$ & $+0.858$ & $+1.34$ & .180 & $+0.313$ & $+0.53$ & .594 \\
$Z_{A\to B\to A}$            & $\mathbf{+4.241}$ & $\mathbf{+9.17}$ & $\mathbf{{<}.001}$ & $+0.132$ & $+0.35$ & .729 & $-1.513$ & $-1.86$ & .063 & $-1.535$ & $-1.73$ & .084 \\
$Z_{\mathrm{H\to AI\to H}}$  & $+0.587$ & $+1.24$ & .214 & $\mathbf{+1.164}$ & $\mathbf{+2.57}$ & $\mathbf{.010}$ & $\mathbf{-9.138}$ & $\mathbf{-10.92}$ & $\mathbf{{<}.001}$ & $\mathbf{-9.120}$ & $\mathbf{-8.66}$ & $\mathbf{{<}.001}$ \\
\bottomrule
\end{tabular}%
}
\end{table}

\subsection{Refining Mesoscale Resolution Across HINA's \texorpdfstring{$K = 6$}{K = 6} MDL Communities}
Table~\ref{tab:mdl_clusters} summarizes all $K = 6$ bipartite communities inferred by \texttt{hina\_\allowbreak communities}. HINA yields an interpretable, parsimonious mesoscale partition: Cluster~5 ($n = 33$, $2.3\%$) isolates pure human solo-writing sessions ($100.0\%$ human text, $0.0\%$ AI acceptance, low diversity $0.922$); Cluster~2 ($n = 198$, $13.8\%$) and Cluster~4 ($n = 70$, $4.9\%$) capture high-diversity AI-collaborative sessions ($54.0\%$ and $66.2\%$ human text); Cluster~0 ($n = 127$, $8.9\%$) captures long, high-volume human-led sessions ($Q = 191.4$); and Cluster~1 ($n = 164$, $11.4\%$) groups compact, lower-diversity sessions. Meanwhile, HINA groups $58.7\%$ of the corpus ($n = 842$: $483$ \emph{user}-led and $359$ \emph{api}-led; $484$ creative and $358$ argumentative) into its primary mesoscale profile, \textbf{MDL Cluster~3}.

\begin{table}[t]
\centering
\caption{Mesoscale summary across all $K = 6$ HINA bipartite MDL communities ($N = 1{,}434$) and complementary within-cluster TT-HINA ownership contrasts (Cliff's $\delta$ for \emph{user} minus \emph{api}; $^{***}p < .001$, $^{**}p < .01$, $^{*}p < .05$).}
\label{tab:mdl_clusters}
\footnotesize
\setlength{\tabcolsep}{4.5pt}
\resizebox{\textwidth}{!}{%
\begin{tabular}{@{}c rrr rr rrr rr rrr@{}}
\toprule
& \multicolumn{3}{c}{\textbf{Size \& Ownership}} & \multicolumn{2}{c}{\textbf{Genre}} & \multicolumn{3}{c}{\textbf{HINA Means}} & \multicolumn{2}{c}{\textbf{Outcomes (\%)}} & \multicolumn{3}{c}{\textbf{Within-Cluster $\delta$ (\emph{user}$-$\emph{api})}} \\
\cmidrule(lr){2-4}\cmidrule(lr){5-6}\cmidrule(lr){7-9}\cmidrule(lr){10-11}\cmidrule(lr){12-14}
\textbf{MDL} & $n$ (\%) & \emph{user} & \emph{api} & Creat. & Arg. & Qty & Div & P.Deg & Human & AI Acc. & $Z_{I_{\mathrm{asym}}}$ & $Z_{A\to B\to A}$ & $Z_{\mathrm{H\to AI\to H}}$ \\
\midrule
C0 & 127 (8.9\%)  &  86 &  41 &  84 &  43 & 191.4 & 1.736 & 3.38 &  79.8 & 74.5 & $+0.03$        & $+0.08$        & $+0.06$ \\
C1 & 164 (11.4\%) &  69 &  95 & 113 &  51 &  92.6 & 1.284 & 2.50 &  71.9 & 71.2 & $\mathbf{-0.33^{***}}$ & $-0.06$ & $\mathbf{+0.46^{***}}$ \\
C2 & 198 (13.8\%) &  17 & 181 & 103 &  95 & 128.9 & 2.010 & 3.28 &  54.0 & 73.8 & $-0.02$        & $+0.26$        & $-0.13$ \\
\textbf{C3} & \textbf{842 (58.7\%)} & \textbf{483} & \textbf{359} & \textbf{484} & \textbf{358} & \textbf{104.2} & \textbf{1.546} & \textbf{2.19} & \textbf{76.2} & \textbf{74.5} & $\mathbf{-0.25^{***}}$ & $\mathbf{+0.24^{***}}$ & $\mathbf{+0.10^{*}}$ \\
C4 &  70 (4.9\%)  &  15 &  55 &  31 &  39 & 154.3 & 2.174 & 5.07 &  66.2 & 73.7 & $-0.06$        & $\mathbf{+0.38^{*}}$ & $-0.07$ \\
C5 &  33 (2.3\%)  &  33 &   0 &   5 &  28 &  35.4 & 0.922 & 1.33 & 100.0 &  0.0 & ---            & ---            & --- \\
\bottomrule
\end{tabular}%
}
\end{table}

\begin{figure}[t]
\centering
\includegraphics[width=\textwidth]{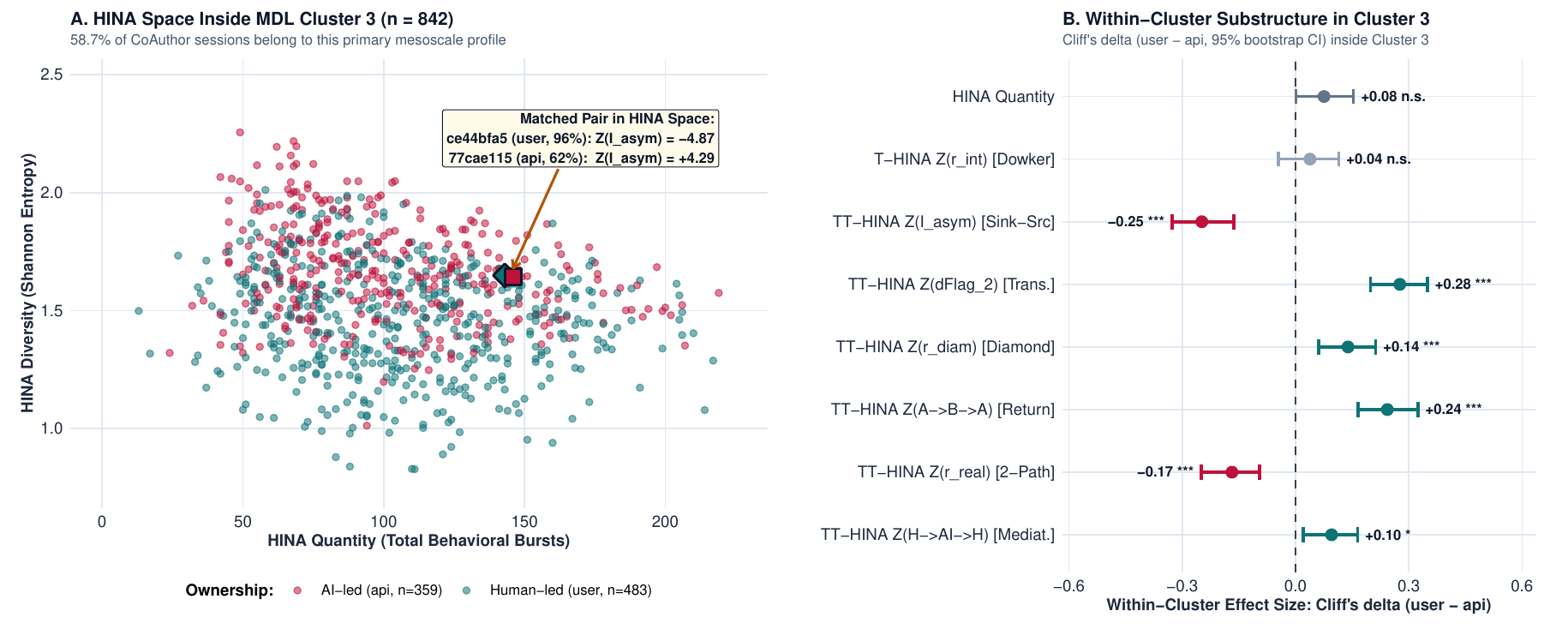}
\caption{Refining mesoscale resolution inside HINA's largest MDL community (Cluster~3, $n = 842$). \textbf{A}: HINA \texttt{quantity} $\times$ \texttt{diversity} space showing \emph{user}-led and \emph{api}-led sessions within Cluster~3 and highlighting a closely matched pair (\texttt{ce44bfa5} vs.\ \texttt{77cae115}). \textbf{B}: Within-cluster Cliff's $\delta$ (95\% bootstrap CI) showing how TT-HINA complements HINA and T-HINA through ownership-related temporal contrasts within Cluster~3.}
\label{fig:substructure}
\end{figure}

Figure~\ref{fig:substructure} illustrates how layering TT-HINA onto HINA's MDL partition refines this broad mesoscale profile while preserving HINA's coarse community summary. Within Cluster~3 ($n = 842$), HINA \texttt{quantity} ($106.2$ vs.\ $101.4$, $p = 0.061$, $\delta = +0.075$) and static Dowker $Z_{r_{\mathrm{int}}}$ ($+0.369$ vs.\ $+0.322$, $p = 0.341$, $\delta = +0.038$) show no significant ownership contrasts. Layering TT-HINA complements this characterization across six temporal metrics (Figure~\ref{fig:substructure}B): transitive flag count $Z_{\mathrm{dFlag}_2}$ ($\delta = +0.28, p < 10^{-11}$), Sink--Source asymmetry $Z_{I_{\mathrm{asym}}}$ ($\delta = -0.248, p = 7.15 \times 10^{-10}$), local return $Z_{A\to B\to A}$ ($\delta = +0.243, p = 1.50 \times 10^{-9}$), 2-path realization $Z_{\mathrm{real}}$ ($\delta = -0.17, p < 10^{-5}$), diamond closure $Z_{r_{\mathrm{diam}}}$ ($\delta = +0.139, p = 5.47 \times 10^{-4}$), and bout mediation $Z_{\mathrm{H\to AI\to H}}$ ($\delta = +0.096, p = 0.018$). Similarly, within Cluster~1 ($n = 164$), TT-HINA characterizes internal temporal differences via $Z_{\mathrm{H\to AI\to H}}$ ($\delta = +0.455, p = 6.82 \times 10^{-7}$) and $Z_{I_{\mathrm{asym}}}$ ($\delta = -0.326, p = 3.66 \times 10^{-4}$).

\subsection{Qualitative Protocol Probe and Exploratory Survey Check}
\begin{figure}[t]
\centering
\includegraphics[width=\textwidth]{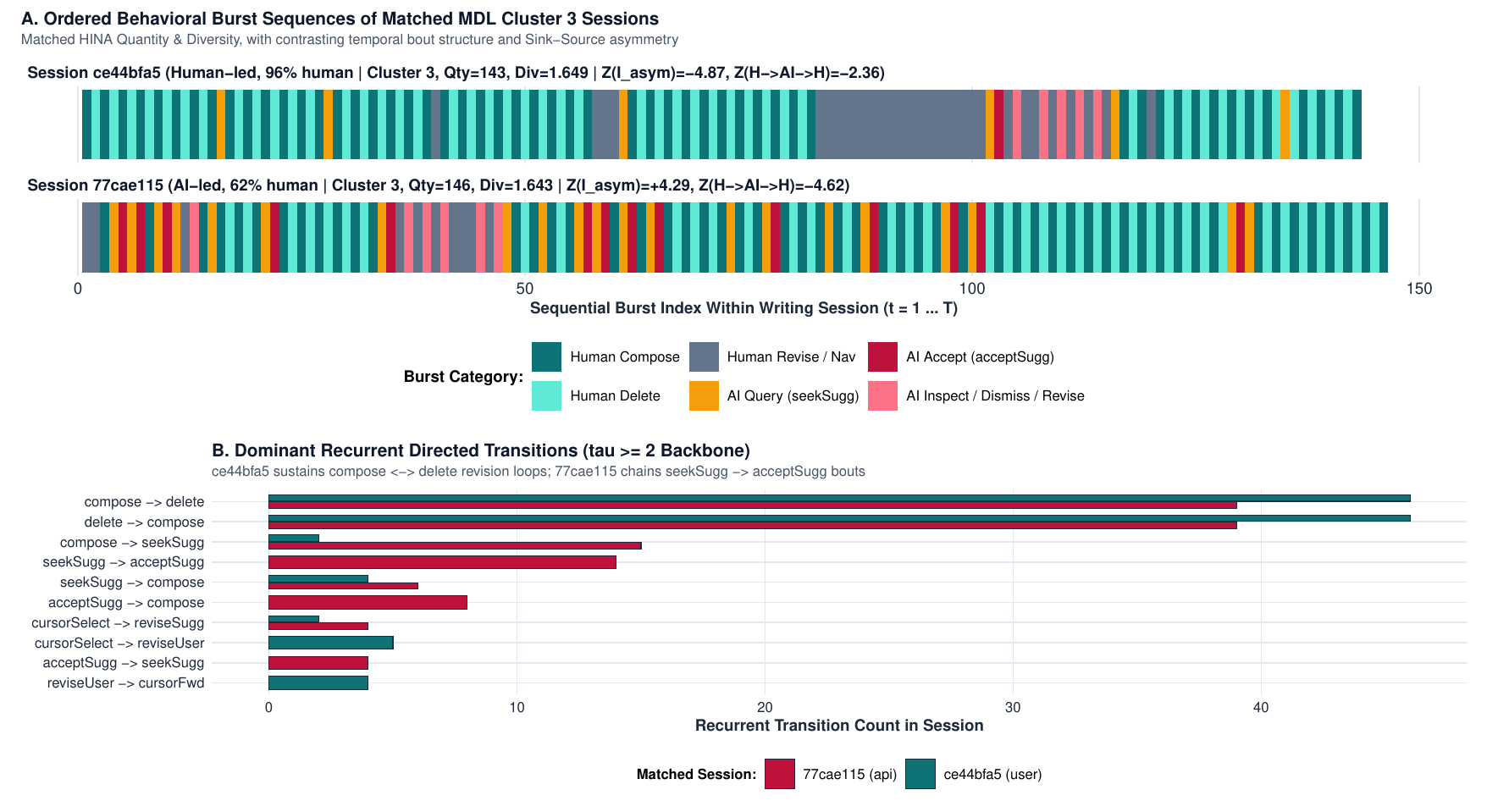}
\caption{Qualitative protocol probe of the matched MDL Cluster~3 pair (\texttt{ce44bfa5} vs.\ \texttt{77cae115}) sharing nearly identical HINA quantity and diversity. \textbf{A}: Ordered sequential burst ribbons ($t = 1 \dots L_s$). \textbf{B}: Dominant recurrent directed transitions ($\tau \ge 2$), illustrating sustained human \texttt{compose} $\leftrightarrow$ \texttt{delete} revision loops in \texttt{ce44bfa5} alongside chained \texttt{seekSugg} $\to$ \texttt{acceptSugg} bouts in \texttt{77cae115}.}
\label{fig:ribbons}
\end{figure}

To connect these topological contrasts to concrete writing processes, we apply a matched-pair qualitative probing workflow within MDL Cluster~3. Figure~\ref{fig:ribbons} compares the highlighted Cluster~3 pair from Figure~\ref{fig:substructure}A: session \texttt{ce44bfa5} (\emph{user}-led, $96\%$ human-written) and session \texttt{77cae115} (\emph{api}-led, $62\%$ human-written). Both sessions share nearly identical coordinates in HINA space (Cluster~3; burst intensity $Q = 143$ vs.\ $146$; Shannon diversity $H = 1.649$ vs.\ $1.643$), yet diverge in TT-HINA ($Z_{I_{\mathrm{asym}}}: -4.87$ vs.\ $+4.29$; $Z_{\mathrm{H\to AI\to H}}: -2.36$ vs.\ $-4.62$).

Inspecting their sequential burst ribbons and $\tau \ge 2$ transition backbones (Figure~\ref{fig:ribbons}A--B) illustrates how temporal topology complements static summaries:
\begin{itemize}[leftmargin=1.6em,itemsep=2pt]
  \item \textbf{Sustained Human Revision Cycles (\texttt{ce44bfa5})}: The writer engages in extended oscillatory cycles of self-composition and immediate deletion/refinement (\texttt{compose} $\leftrightarrow$ \texttt{delete}, $>45$ recurrent transitions in each direction, accompanied by \texttt{cursorSelect} $\to$ \texttt{reviseUser} $\to$ \texttt{cursorFwd}), invoking AI suggestions sparsely and branching outward from composition into varied revision states ($Z_{I_{\mathrm{asym}}} = -4.87$).
  \item \textbf{Bout-Clustered AI Continuation Sequences (\texttt{77cae115})}: Between shorter editing segments, the writer enters concentrated AI interaction bouts---chaining \texttt{compose} $\to$ \texttt{seekSugg} $\to$ \texttt{acceptSugg} and consecutive \texttt{acceptSugg} $\to$ \texttt{seekSugg} $\to$ \texttt{acceptSugg} transitions ($14$--$15$ recurrent occurrences), yielding net many-to-one sink convergence onto \texttt{compose}/\texttt{acceptSugg} ($Z_{I_{\mathrm{asym}}} = +4.29$) and pronounced bout segmentation ($Z_{\mathrm{H\to AI\to H}} = -4.62$).
\end{itemize}

Additional matched Cluster~3 pairs identified via Euclidean nearest-neighbor matching in standardized $(Q, H)$ space show parallel patterns:
\begin{itemize}[leftmargin=1.6em,itemsep=2pt]
  \item \textbf{Argumentative Matched Pair} (HINA distance $0.16$): Session \texttt{5fc3814b} (\emph{api}-led, $24\%$ human; $Q = 157, H = 1.435$) versus session \texttt{19e0638a} (\emph{user}-led, $96\%$ human; $Q = 152, H = 1.412$). Session \texttt{5fc3814b} repeatedly chains \texttt{seekSugg} $\to$ \texttt{acceptSugg} $\to$ \texttt{compose} ($Z_{I_{\mathrm{asym}}} > +10, Z_{A\to B\to A} = -2.69, Z_{\mathrm{H\to AI\to H}} = -4.67$), whereas \texttt{19e0638a} sustains thirty-plus \texttt{compose} $\leftrightarrow$ \texttt{delete} self-editing oscillations after an early query ($Z_{I_{\mathrm{asym}}} = -3.27, Z_{A\to B\to A} = +6.69$).
  \item \textbf{Creative Matched Pair} (HINA distance $0.09$): Session \texttt{2a907d5c} (\emph{api}-led, $54\%$ human; $Q = 111, H = 1.500$) versus session \texttt{0b75e34d} (\emph{user}-led, $88\%$ human; $Q = 108, H = 1.511$). While static HINA coordinates and Dowker integration remain close, TT-HINA distinguishes iterative human drafting ($Z_{I_{\mathrm{asym}}} = -3.21, Z_{A\to B\to A} = +5.98$) from chained AI continuation bouts ($Z_{I_{\mathrm{asym}}} > +10, Z_{A\to B\to A} = -0.12, Z_{\mathrm{H\to AI\to H}} = -4.81$).
\end{itemize}

In the small post-writing survey subset ($n = 40$ sessions), exploratory Mann--Whitney comparisons have limited statistical power ($p > 0.05$ across all HINA and topological metrics), though $Z_{\mathrm{H\to AI\to H}}$ exhibits moderate directional differences for writer confidence (High $n=19$ vs.\ Low $n=21$: $-3.03$ vs.\ $-3.80$, $\delta = +0.328, p = 0.078$) and perceived human ownership ($n=16$ vs.\ $24$: $-3.92$ vs.\ $-3.12$, $\delta = -0.339, p = 0.075$), pointing to future studies with larger self-report samples.

\subsection{RQ3: Sensitivity, Backbone Thresholds, and \texorpdfstring{$B = 10{,}000$}{B = 10,000} Null Convergence}
\begin{figure}[t]
\centering
\includegraphics[width=\textwidth]{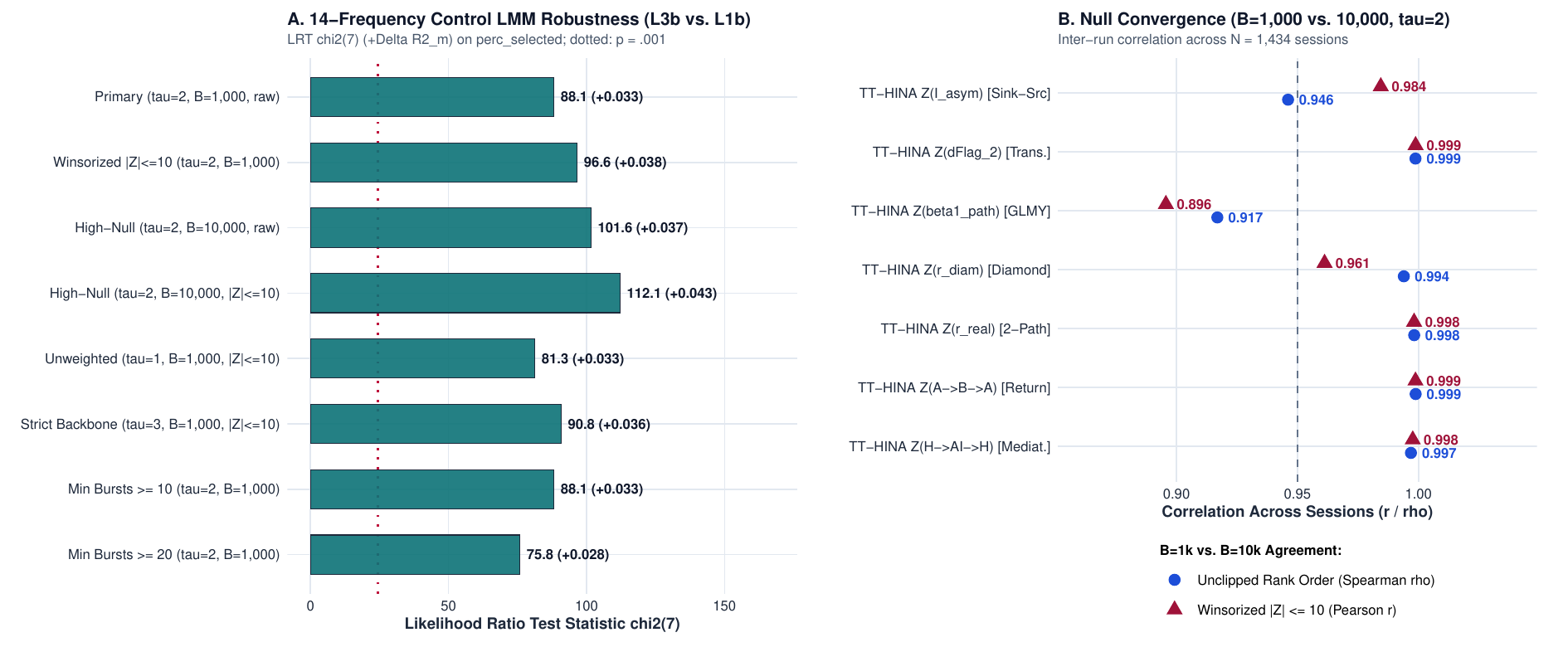}
\caption{Sensitivity and null-model convergence diagnostics. \textbf{A}: 14-frequency control LMM likelihood ratio statistic $\chi^2(7)$ and $\Delta R^2_m$ (L3b vs.\ L1b on \texttt{perc\_selected}) across backbone thresholds $\tau \in \{1, 2, 3\}$, $B = 10{,}000$, Winsorization, and length filtering. \textbf{B}: Inter-run agreement ($N = 1{,}434$) between $B = 1{,}000$ and $B = 10{,}000$ sequence-shuffle nulls at $\tau = 2$.}
\label{fig:sensitivity}
\end{figure}

To address RQ3, we evaluated $11$ sensitivity specifications (Table~\ref{tab:sensitivity} and Figure~\ref{fig:sensitivity}): varying the directed transition threshold $\tau \in \{1, 2, 3\}$, scaling sequence-shuffle permutations tenfold from $B = 1{,}000$ to $B = 10{,}000$ at $\tau = 2$, bounding extreme tails via Winsorization ($|Z| \le 10$ and $|Z| \le 5$), and increasing minimum session-length cutoffs ($L_s \ge 10$ and $L_s \ge 20$).

\begin{table}[t]
\centering
\caption{Sensitivity and convergence analysis across directed backbone thresholds ($\tau \in \{1, 2, 3\}$), tenfold null scaling ($B = 10{,}000$), extreme-tail Winsorization ($|Z| \le 10, |Z| \le 5$), and minimum burst-length cutoffs. LMM columns report nested LRT $\chi^2(7)$, two-sided $p$, and $\Delta R^2_m$ for \textbf{L3 vs.\ L1} (relative to HINA) and \textbf{L3b vs.\ L1b} (relative to HINA + all 14 static frequencies).}
\label{tab:sensitivity}
\footnotesize
\setlength{\tabcolsep}{4.2pt}
\resizebox{\textwidth}{!}{%
\begin{tabular}{@{}l r rrr rrr rrr@{}}
\toprule
& & \multicolumn{3}{c}{\textbf{\texttt{written\_by\_human} (L3b vs.\ L1b)}} & \multicolumn{3}{c}{\textbf{\texttt{perc\_selected} (L3 vs.\ L1)}} & \multicolumn{3}{c}{\textbf{\texttt{perc\_selected} (L3b vs.\ L1b)}} \\
\cmidrule(lr){3-5}\cmidrule(lr){6-8}\cmidrule(lr){9-11}
\textbf{Sensitivity Regime} & $N$ & $\Delta R^2_m$ & $\chi^2(7)$ & $p$-value & $\Delta R^2_m$ & $\chi^2(7)$ & $p$-value & $\Delta R^2_m$ & $\chi^2(7)$ & $p$-value \\
\midrule
Primary ($\tau{=}2, B{=}1{,}000$, raw)          & 1,434 & $+.0053$ & 27.26 & $3.0{\times}10^{-4}$ & $+.0788$ & 142.56 & $1.5{\times}10^{-27}$ & $+.0334$ &  88.14 & $3.0{\times}10^{-16}$ \\
Winsorized $|Z|{\le}10$ ($\tau{=}2, B{=}1\text{k}$)& 1,434 & $+.0043$ & 21.26 & $3.4{\times}10^{-3}$ & $+.0841$ & 147.20 & $1.6{\times}10^{-28}$ & $+.0382$ &  96.61 & $5.4{\times}10^{-18}$ \\
Winsorized $|Z|{\le}5$ ($\tau{=}2, B{=}1\text{k}$) & 1,434 & $+.0059$ & 16.71 & $1.9{\times}10^{-2}$ & $+.0836$ & 137.30 & $1.9{\times}10^{-26}$ & $+.0355$ &  83.20 & $3.1{\times}10^{-15}$ \\
High-Null ($\tau{=}2, B{=}10\text{k}$, raw)      & 1,434 & $+.0063$ & 32.58 & $3.2{\times}10^{-5}$ & $+.0840$ & 159.30 & $4.6{\times}10^{-31}$ & $+.0368$ & 101.60 & $5.0{\times}10^{-19}$ \\
High-Null ($\tau{=}2, B{=}10\text{k}, |Z|{\le}10$)& 1,434 & $+.0045$ & 27.98 & $2.2{\times}10^{-4}$ & $+.0909$ & 163.10 & $7.1{\times}10^{-32}$ & $+.0429$ & 112.14 & $3.3{\times}10^{-21}$ \\
Unweighted ($\tau{=}1, B{=}1\text{k}$, raw)      & 1,434 & $+.0056$ & 24.83 & $8.1{\times}10^{-4}$ & $+.0876$ & 148.20 & $9.9{\times}10^{-29}$ & $+.0326$ &  81.48 & $6.9{\times}10^{-15}$ \\
Unweighted ($\tau{=}1, B{=}1\text{k}, |Z|{\le}10$)& 1,434 & $+.0053$ & 17.84 & $1.3{\times}10^{-2}$ & $+.0915$ & 152.00 & $1.6{\times}10^{-29}$ & $+.0327$ &  81.26 & $7.6{\times}10^{-15}$ \\
Strict Backbone ($\tau{=}3, B{=}1\text{k}$, raw) & 1,434 & $+.0054$ & 23.84 & $1.2{\times}10^{-3}$ & $+.0795$ & 142.70 & $1.4{\times}10^{-27}$ & $+.0360$ &  90.71 & $8.8{\times}10^{-17}$ \\
Strict Backbone ($\tau{=}3, B{=}1\text{k}, |Z|{\le}10$)& 1,434 & $+.0042$ & 20.70 & $4.2{\times}10^{-3}$ & $+.0801$ & 144.80 & $5.1{\times}10^{-28}$ & $+.0358$ &  90.75 & $8.7{\times}10^{-17}$ \\
Min Length $L_s {\ge} 20$ ($\tau{=}2, B{=}1\text{k}$) & 1,430 & $+.0083$ & 38.94 & $2.0{\times}10^{-6}$ & $+.0804$ & 144.70 & $5.2{\times}10^{-28}$ & $+.0283$ &  75.82 & $9.8{\times}10^{-14}$ \\
\bottomrule
\end{tabular}%
}
\end{table}

Three methodological observations emerge:
\begin{enumerate}[leftmargin=1.8em,itemsep=2pt]
  \item \textbf{Rare-Event Variance Scaling Under $B = 1{,}000$ vs.\ $B = 10{,}000$}: Comparing $B = 1{,}000$ and $B = 10{,}000$ at $\tau = 2$ (Figure~\ref{fig:sensitivity}B) aligns closely with Proposition~\ref{prop:tail}. Metrics with smooth null support show near-unity raw Pearson correlations ($Z_{A\to B\to A}: r = 0.9988$; $Z_{\mathrm{real}}: r = 0.9983$; $Z_{\mathrm{H\to AI\to H}}: r = 0.9977$, with $0.0\%$ of sessions exceeding $|Z| > 10$; $Z_{\mathrm{dFlag}_2}: r = 0.9952$). Meanwhile, discrete rare-event invariants ($Z_{\beta_1^{\mathrm{path}}}, Z_{I_{\mathrm{asym}}}, Z_{r_{\mathrm{diam}}}$) exhibit expected tail expansion as $B$ increases tenfold (mean $Z_{\beta_1^{\mathrm{path}}}$ shifts from $+5.81$ to $+7.63$ as sessions with $|Z|>1.96$ move from $43.3\%$ to $47.4\%$), while maintaining high rank-order ($\rho = 0.917\text{--}0.994$) and Winsorized $|Z| \le 10$ ($r = 0.896\text{--}0.984$) agreement.
  \item \textbf{Stability Under Winsorization and $B = 10{,}000$}: Bounding extreme tail values at $|Z| \le 10$ (affecting $0.0\%$ of $Z_{\mathrm{H\to AI\to H}}$, $1.26\%$ of $Z_{I_{\mathrm{asym}}}$, and $20.5\%$ of $Z_{\beta_1^{\mathrm{path}}}$) increases 14-frequency control LMM fit on \texttt{perc\_selected} from $\chi^2(7) = 88.14$ to $\chi^2(7) = 96.61$ ($p = 5.40 \times 10^{-18}$, $\Delta R^2_m = +0.0382$) at $B = 1{,}000$, and reaches $\mathbf{\chi^2(7) = 112.14}$ ($p = 3.31 \times 10^{-21}$, $\Delta R^2_m = +0.0429$) at $B = 10{,}000$. Stricter clipping at $|Z| \le 5$ similarly retains $\chi^2(7) = 83.20$ ($p = 3.06 \times 10^{-15}$).
  \item \textbf{Consistency Across Backbone Thresholds $\tau \in \{1, 2, 3\}$ and Session Lengths}: Across unweighted transitions ($\tau = 1$, L3b $\chi^2(7) = 81.48$), recurrent transitions ($\tau = 2$, $\chi^2(7) = 88.14$), stricter $\tau = 3$ backbones ($\chi^2(7) = 90.71$), and length-filtered sessions with $L_s \ge 20$ bursts ($N = 1{,}430$, \texttt{written\_by\_human} L3b $\chi^2(7) = 38.94, p = 2.01 \times 10^{-6}$; \texttt{perc\_selected} L3b $\chi^2(7) = 75.82, p = 9.76 \times 10^{-14}$), the substantive findings remain consistent across all tested specifications.
\end{enumerate}

\section{Methodological Reflections, Guardrails, and Extension Roadmap}
\label{sec:discussion}

\subsection{Targeted Higher-Order Extensions Under Specific Data Conditions}
Considered alongside companion investigations of co-occurrence complexes~\citep{yasutake2026beyond} and directed transition topology~\citep{yasutake2026directed}, our findings suggest that higher-order extensions to HINA should be matched selectively to data characteristics. In large, open-ended lexical, concept, or tag spaces ($d \gg 10^2$), static bipartite projections accumulate numerous phantom clique triangles, making static Dowker complexes informative~\citep{yasutake2026beyond}. By contrast, in compact, theory-driven behavioral vocabularies such as the 14-code CoAuthor scheme examined here ($d = 14$ codes; moderate episode density)~\citep{cheng2024evidence,saqr2025tna,feng2026hina}, static T-HINA approaches saturation. This result is consistent with HINA's effective characterization of static co-occurrence structure through dyadic statistical pruning and MDL community detection~\citep{kirkley2025reducibility,feng2026hina}, rather than indicating a universal property of static topology across all vocabulary scales.

Temporal directed topology (TT-HINA) provides incremental value in this setting because it characterizes complementary sequential regularities---bout segmentation, sink--source convergence asymmetry, and non-Markovian path closure---that static bipartite incidence matrices are not designed to represent. Just as retaining edge orientation in TNA preserves reciprocal regulatory loops and directional convergence~\citep{yasutake2026directed}, integrating TT-HINA with HINA retains HINA's interpretable three-level static foundation while characterizing temporal substructure within broad MDL communities and explaining additional variance in AI suggestion acceptance beyond static behavioral proportions.

\subsection{Epistemological Guardrails: Statistical Departures vs.\ Pedagogical Hypotheses}
When applying topological descriptors to learning process data, it is important not to equate structural network invariants directly with latent cognitive or pedagogical states. We maintain an explicit two-tier interpretive boundary:
\begin{enumerate}[leftmargin=1.8em,itemsep=2pt]
  \item \textbf{Tier 1 (Mathematical and Statistical Departures)}: Null-normalized $Z$-scores quantify empirical departures of an observed behavioral sequence from a specified permutation ensemble. For example, $Z_{\mathrm{H\to AI\to H}} = -3.54$ establishes a statistical departure showing that human and AI bursts occur in temporally clustered bouts rather than random single-step alternations conditional on exact session frequencies; $Z_{I_{\mathrm{asym}}} > 0$ indicates net many-to-one transition convergence onto hub states; and $Z_{\beta_1^{\mathrm{path}}} > 0$ indicates recurrent directed cycles unclosed by digons, transitive shortcuts, or two-step diamonds.
  \item \textbf{Tier 2 (Pedagogical Working Hypotheses)}: Connecting Tier~1 structural patterns to substantive educational interpretations---such as viewing negative $Z_{I_{\mathrm{asym}}}$ and positive $Z_{A\to B\to A}$ as reflective authorial agency or chained \texttt{seekSugg} $\to$ \texttt{acceptSugg} bouts as uncritical cognitive offloading---represents a \emph{working hypothesis} rather than a direct psychological measurement. Chained AI suggestion acceptance in creative writing, for instance, may reflect deliberate exploratory ideation or scaffolding just as plausibly as passive delegation. Accordingly, TT-HINA metrics are best used to \emph{locate and sample} contrasting sessions within HINA MDL clusters (as in Figure~\ref{fig:ribbons}) for qualitative protocol analysis of text revisions and learner discourse.
\end{enumerate}

\subsection{Extension Roadmap: An Optional Fourth Analytical Layer}
A natural direction for HINA's continued methodological development is an \emph{optional fourth analytical layer} that preserves HINA's original three-level architecture and parsimony~\citep{feng2025hina,feng2026hina}. Without prescribing specific package or function naming, such an optional layer could integrate into existing HINA workflows along three lines:
\begin{itemize}[leftmargin=1.6em,itemsep=2pt]
  \item \textbf{Shared Event-Log Inputs}: Accepting timestamped interaction logs alongside the bipartite or tripartite inputs already used in HINA, with optional node-partition labels distinguishing learner actions from digital resource or AI-agent actions.
  \item \textbf{Sequence-Shuffle Temporal Baselines}: Performing optional run-length burst compression, constructing recurrent session transition digraphs (e.g., $\tau = 2$), and computing sequence-shuffle $Z$-scores (alongside Winsorized $\widetilde{Z}$-scores such as $|Z| \le 10$ to guard against rare-event tail variance in Proposition~\ref{prop:tail}) for directed Sink--Source asymmetry, GLMY $\beta_1^{\mathrm{path}}$, diamond closure, and heterogeneous 2-path mediation.
  \item \textbf{Connection to Mesoscale Probing}: Linking within-cluster temporal contrasts directly to HINA's MDL community assignments and node-level quantity/diversity summaries, enabling researchers and practitioners to identify matched session pairs for qualitative inspection within HINA's analytical and visualization workflow~\citep{feng2026hina}.
\end{itemize}

\subsection{Limitations and Future Directions}
Several limitations bound the present study and suggest directions for future research. First, our empirical analysis focuses on single-author human--AI co-writing in CoAuthor~\citep{lee2022coauthor,cheng2024evidence}; extending integrated HINA + TT-HINA analysis to multi-learner AI-assisted collaborative groups---a primary application domain of HINA~\citep{feng2026hina}---will allow examining heterogeneous transitions across peer-to-peer, learner-to-AI, and learner-to-artefact ties simultaneously. Second, run-length compression abstracts away burst duration and keystroke volume to isolate state-transition order; incorporating weighted or continuous-time persistent path homology~\citep{chowdhury2018pph} and phase-indexed filtrations across writing stages ($\Phi$) merits investigation. Third, because the CoAuthor post-writing survey subset is small ($n = 40$), combining HINA and temporal topology with larger-scale think-aloud protocols, eye-tracking, and rubric-based writing assessments will be important for testing Tier~2 pedagogical hypotheses.

\section{Conclusion}
\label{sec:conclusion}

Heterogeneous Interaction Network Analysis~\citep{feng2025hina,feng2026hina} provides a principled, unified three-level framework for modeling multi-entity learning interactions across individual, dyadic, and mesoscale levels. Building on this methodological foundation across $1{,}434$ human--AI co-writing sessions, our empirical comparison indicates that higher-order topological extensions to HINA benefit from selective alignment with data conditions: in this compact 14-code behavioral vocabulary, static multi-way co-occurrence complexes (T-HINA) saturate, consistent with HINA's effective characterization of static structure, whereas integrating temporal directed and path-homological descriptors (TT-HINA) with HINA improves writer-grouped ownership and genre classification, characterizes temporal substructure within HINA's MDL communities, and explains additional variance in AI suggestion acceptance beyond all 14 static behavioral proportions. Conceived as an optional fourth analytical layer paired with qualitative protocol probing, temporal topology offers a lightweight, complementary extension that preserves HINA's interpretability and parsimony.

\section*{Reproducibility and Data Availability}
This study analyzes the publicly available CoAuthor dataset~\citep{lee2022coauthor} with the LAK'24 behavioral coding tables released by Cheng et al.~\citep{cheng2024evidence}, building on the open-source \texttt{hina} Python package~\citep{feng2025hina}. The \textbf{ChronoPlex} software framework (\emph{Chrono-Topological Network Analysis of Dynamic Polyadic Learning Complexes}) is openly available at \url{https://github.com/igu-lab/chronoplex} and permanently archived on Zenodo~\citep{yasutake2026chronoplex} (\href{https://doi.org/10.5281/zenodo.24636993}{\texttt{doi:10.5281/zenodo.24636993}}). All preprocessing routines, T-HINA/TT-HINA topological implementations, exact ML linear mixed models, worker-clustered bootstrap evaluations, sensitivity scripts ($B = 10{,}000$, $\tau \in \{1, 2, 3\}$, and Winsorization checks), and figure-generation pipelines specific to this study are located in \texttt{papers/2026\_tt\_hina/}.

\section*{Acknowledgments}
This work was supported by JSPS KAKENHI Grant Numbers JP25K00845, JP25K21951, JP26K00528, and JP26K22187.

\bibliographystyle{unsrtnat}
\bibliography{references}

\end{document}